\documentclass[aps,prl,reprint,nofootinbib,floatfix]{revtex4-2}
\usepackage{amsmath,amssymb,graphicx,bm}
\usepackage{microtype,booktabs}
\usepackage[hidelinks]{hyperref}
\hypersetup{pdftitle={Sum Rules for Virtual-Photon Polarization at Landau-Level Thresholds},pdfauthor={Xinyang Wang}}
\graphicspath{{paper/}{./}}
\makeatletter
\@ifundefined{Gread@transgroupfalse}{}{\let\Gread@transgrouptrue\Gread@transgroupfalse}
\makeatother

\newcommand{\tr}{\operatorname{tr}}
\begin{document}
\raggedbottom
\title{Sum Rules for Virtual-Photon Polarization at Landau-Level Thresholds}
\author{Xinyang Wang}
\email{wangxy@aust.edu.cn}
\affiliation{Center for Fundamental Physics, School of Mechanics and Optoelectronic Physics, Anhui University of Science and Technology, Huainan, Anhui 232001, China}
\date{December 21, 2026}
\begin{abstract}
We derive one-loop sum rules for dileptons emitted perpendicular to a uniform magnetic field in a collisionless quark plasma. At the $(n,n)$ annihilation threshold ($n\ge1$), switching from the helicity to the field axis shifts the $2n$ zeros of the polar anisotropy but leaves their mean squared momentum unchanged. For an isolated channel $j>n\ge2$, the zeros of a mass-weighted angular moment fix both Landau indices and $|Q_f eB|$. Even when thresholds overlap, a negative value of this moment sets a lower bound on the weighted yield fraction from annihilation between distinct excited levels.
\end{abstract}
\maketitle

Dilepton angular distributions encode the polarization of the virtual photon \cite{Faccioli,Baym}. They probe the momentum anisotropy of the quark-gluon plasma \cite{Coquet,Wu,Gao} and the production mechanism \cite{Speranza,Seck}. NA60 found an angular distribution consistent with isotropy for excess dimuons in the Collins--Soper frame \cite{NA60}.

A magnetic field introduces Landau thresholds in the dilepton rate \cite{Wang2021,Wang2022,Wang2024,Das} and affects polarization even in the weak-field regime \cite{WeiYan}. At zero pair momentum the polar anisotropy oscillates as successive thresholds open \cite{He}.

Here we vary the pair momentum $k$ perpendicular to the field at a fixed threshold energy. Landau energies are independent of $k$, while the wave function overlaps vary with $k$ \cite{HTY}. For a quark and antiquark in the same excited level $n$, the polar anisotropy vanishes at $2n$ momenta. The helicity and field axes give different zeros with the same mean $k^2$.

Can lepton angles still identify an annihilation contribution when thresholds overlap? We construct a mass-weighted angular moment that isolates an interference term in the transverse current. For any nonnegative weight in the true invariant mass, only annihilation between distinct excited levels can make this moment negative at one loop.

\begin{figure*}[t]
\includegraphics[width=.98\textwidth]{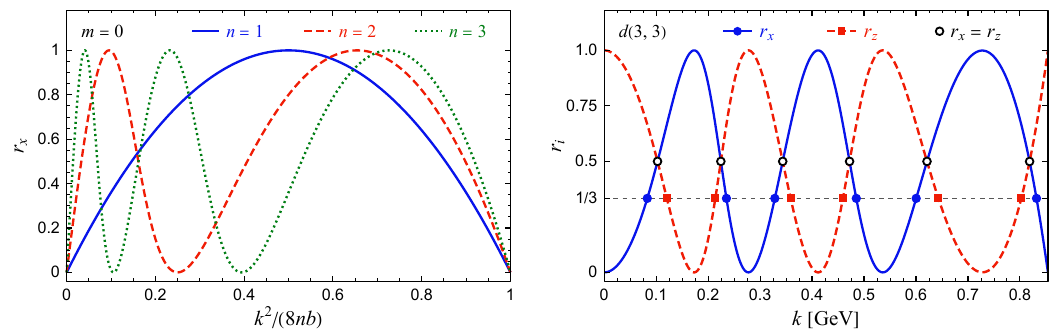}
\caption{Longitudinal polarization fraction $r_x$ at threshold in the chiral limit (left) and polarization fractions $r_x$ and $r_z$ at the $d(3,3)$ threshold for $m=5$ MeV and $|eB|\simeq0.091~\mathrm{GeV}^2$ (right). Dots, squares and open circles mark $r_x=1/3$, $r_z=1/3$ and $r_x=r_z$, respectively. Each condition is met at six values of $k$. All three sets have the same mean $k^2$.}
\label{fig:states}
\end{figure*}

\textit{Virtual-photon polarization.}---In the plasma rest frame let $\bm B=B\hat{\bm z}$ be uniform and $q^\mu=(\omega,k,0,0)$ with $M^2=\omega^2-k^2>0$. In the pair rest frame we retain the original momentum direction as the $x$ axis, with $y$ along $\bm B\times\bm q$.

Let $S_{ij}$ denote the real symmetric part of the unnormalized virtual-photon emission tensor in this basis. At one loop $S_{ij}=\sum_c\int s_{ij}^{(c)}\,d\nu_c$, with projected spin-summed current tensor $s^{(c)}$ and nonnegative rate measure $d\nu_c$ for channel $c$ [Eq.~\eqref{eq:fold}].

With $Y=\tr S$ and $R=S/Y$, the polarization fractions are $r_i=R_{ii}$ ($x$ longitudinal, $z$ along the field). For free leptons with $M\gg2m_\ell$, the positive lepton direction $\hat{\bm\ell}$ has the normalized distribution $3(1-\hat\ell_iR_{ij}\hat\ell_j)/(8\pi)$ \cite{Wang2022}. Its second moments give
\begin{equation}
 C_{ij}\equiv r_i-r_j=-5\langle\hat\ell_i^2-\hat\ell_j^2\rangle .
 \label{eq:moment}
\end{equation}
For polar axis $z$, $C_{xy}=-5\langle\sin^2\theta_\ell\cos2\phi_\ell\rangle$ fixes $\lambda_\phi=-C_{xy}/(1+r_z)$.

Consider a minimally coupled Dirac fermion and antifermion in level $n\ge1$, with mass $m$, charges $\pm Q_fe$ and momenta $\pm p_z$ along the field. Let $b=|Q_feB|$, $t^2=2nb$, $E^2=m^2+p_z^2+t^2$ and $\omega=2E$. At $u=k^2/(2b)$ the diagonal oscillator form factors differ by
\begin{equation}
 D(u)=e^{-u/2}(L_n-L_{n-1})=-\frac{u}{n}e^{-u/2}L_{n-1}^{1},
 \label{eq:overlaps}
\end{equation}
where all Laguerre polynomials have argument $u$. Related form factors occur in graphene \cite{Graphene} and Landau-state profiles \cite{Hashimoto}. Using $D'=-e^{-u/2}(L_n+L_{n-1})/2$, we obtain the diagonal entries of $s=s^{(c)}$ for $(n,n)$ annihilation,
\begin{align}
 (s_{xx},s_{yy})&=\frac{2ue^{-u}}{n\omega^2}[L_{n-1}^{1}]^2(M^2,\omega^2-8nb),\nonumber\\
 E^2s_{zz}&=\tfrac12 m^2D^2+2(m^2+t^2)(D')^2
 \label{eq:rule}
\end{align}
up to a common factor. Primes denote $u$ derivatives. Equation~\eqref{eq:rule} also follows by projecting the photon conversion tensor of Ref.~\cite{HTY}. The thermal tensor is given in Ref.~\cite{Fukushima}. Current conservation, $\omega J^0=kJ^x$, gives $J^{\star x}=MJ^x/\omega$ in the pair rest frame.

At threshold ($p_z=0$), $M^2s_{yy}=4m^2s_{xx}$. The Laguerre equation gives $uD''=(u/4-n)D$. In the chiral limit this yields
\begin{equation}
 s_{xx}=D_x=-2DD'',\qquad s_{zz}=D_z=2(D')^2 .
 \label{eq:chiral}
\end{equation}
In $0<u<4n$, $r_x$ reaches unity $n$ times and vanishes $n-1$ times [Fig.~\ref{fig:states} (left)]. At these extrema only one diagonal entry survives. Positivity of $R$ then implies a pure state.

The $n$ simple zeros of $D$ include the origin. Since $D$ decays at infinity, $D'$ has a zero between each consecutive pair and one beyond the last. These exhaust the $n$ roots of $D'$. At each such extremum $DD''<0$, so $u<4n$ and the photon is longitudinal. Positive zeros of $D$ give field-parallel polarization even at finite $m,p_z$ \cite{SM}.

\textit{Sum rules for the angular zeros.}---For arbitrary $m,p_z$, Eq.~\eqref{eq:rule} gives
\begin{align}
 G(u)&\equiv e^u(s_{xx}-s_{zz})\nonumber\\
 &=\frac{2u}{n}\big[L_{n-1}^1\big]^2-\gamma\big[(L_n)^2+(L_{n-1})^2\big],
 \label{eq:zeros}
\end{align}
where $\gamma=(m^2+2nb)/E^2$. At threshold $\gamma=1$ and $s_{xx}-s_{zz}=D_x-D_z=-(D^2)''$ independently of $m$. Hence $C_{xz}$ vanishes at the inflection points of $D^2$, which also enters the graphene response [Eq.~\eqref{eq:graphene}].

For any $p_z$, $G<0$ at every zero of $D$, including $u=0$. At $D'=0$, $G=e^uD^2(4n/u-\gamma)/2>0$. As $k\to2E$, $s_{xx}$ vanishes while $s_{zz}>0$ since $u\to2E^2/b\ge4n$ lies beyond all zeros of $D'$. These $2n$ sign changes exhaust the degree of $G$, implying simple roots.

The leading two coefficients and the constant term of $(n!)^2G$ are $-\gamma$, $2n(1+n\gamma)$, and $-2\gamma(n!)^2$. For the $2n$ zeros $k_j$ we thus obtain
\begin{equation}
 \frac{1}{2n}\sum_j k_j^2=2b\left(n+\frac1\gamma\right),\quad
 \prod_j k_j^2=2(n!)^2(2b)^{2n}.
 \label{eq:sum}
\end{equation}
The product is independent of $p_z$. At threshold, counting all zeros fixes $n$, and either relation gives $b$.

\begin{figure*}[t]
\includegraphics[width=.98\textwidth]{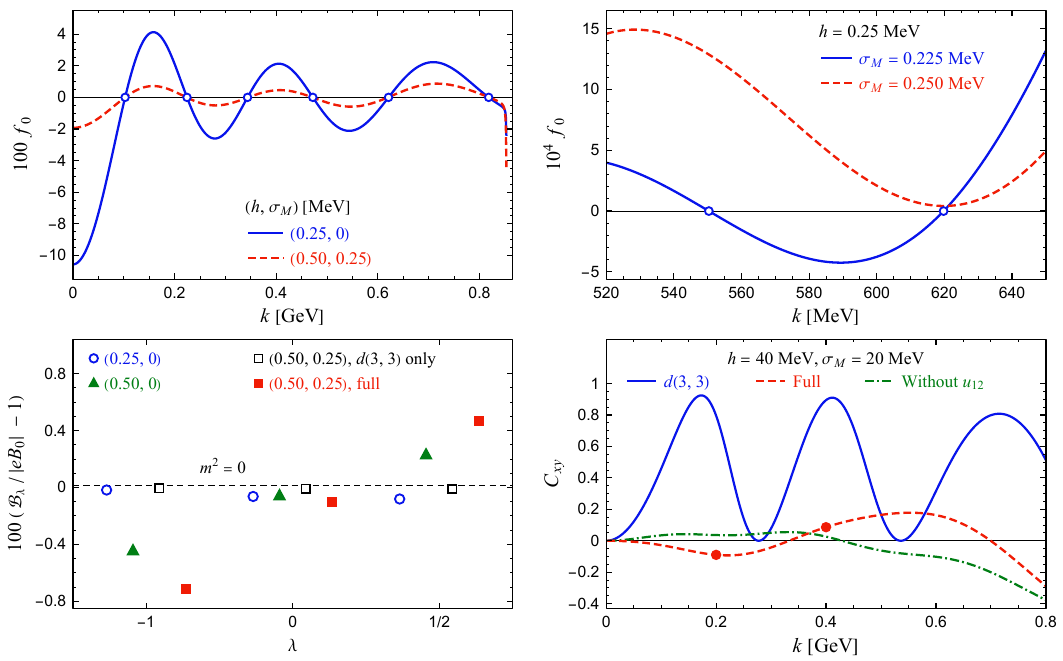}
\caption{Dilepton angular moments in a two-flavor plasma at $T=160$ MeV. The upper panels show the effect of mass resolution on $f_0$ over the full momentum range (left) and near the fifth $d(3,3)$ zero (right). Circles mark zeros of the solid curves. Lower left, field shifts inferred from six crossings for each $\lambda$. The dashed line marks the threshold bound. Symbols are offset horizontally and $(h,\sigma_M)$ are in MeV. In the lower right panel, removing $u(1,2)$ and $u(2,1)$ annihilation ($u_{12}$) reverses the sign of $C_{xy}$ at $k=0.2$ GeV and leaves it positive at $0.4$ GeV (dots).}
\label{fig:d33}
\end{figure*}

After azimuthal integration the distribution about axis $i$ is proportional to $1+\lambda_\theta^{(i)}\cos^2\theta_i$, with $\lambda_\theta^{(i)}=(1-3r_i)/(1+r_i)$. It is flat for $r_i=1/3$ even if the other two fractions differ.

All three sets of crossings in Fig.~\ref{fig:states} (right) are zeros of
\begin{equation}
 L_\lambda=C_{xz}-\lambda C_{xy},\qquad \lambda<1 .
 \label{eq:family}
\end{equation}
Here $L_{-1}=3r_x-1$ and $L_{1/2}=(1-3r_z)/2$. At threshold $s_{xx}-s_{yy}=D_x/(1+\eta_n)$ with $\eta_n=m^2/(2nb)$. Hence $(\tr s)L_\lambda=A_\lambda D_x-D_z$, where $A_\lambda=1-\lambda/(1+\eta_n)>0$. Changing $\lambda$ moves a horizontal line at height $1/(1+A_\lambda)$ across the chiral curve $D_x/(D_x+D_z)$. The extrema of the curve and the degree of the resulting polynomial imply $2n$ simple crossings.

The sum of the intersection coordinates $u_j$ is independent of the height because $e^u(D_x+D_z)=(2/n)\sum_{j=0}^{n-1}[L_j(u)]^2$ has degree $2n-2$ \cite{SM}. Subtracting a multiple of it from $e^uD_x$ leaves the two highest coefficients unchanged and modifies the constant term. For the $2n$ zeros $k_j(\lambda)$ we obtain
\begin{equation}
 \overline{k^2}_\lambda=2b(n+1),\qquad
 P_\lambda\equiv\prod_j k_j^2(\lambda)=\frac{4(n!)^2(2b)^{2n}}{1+A_\lambda}.
 \label{eq:familyrules}
\end{equation}
Let $\chi_-=2(P_0/P_{-1}-1)$ and $\chi_+=4(1-P_0/P_{1/2})$. At $\omega_n=2\sqrt{m^2+2nb}$, Eq.~\eqref{eq:familyrules} gives
\begin{equation}
 0<\chi_-=\chi_+=\frac{4n\,\overline{k^2}_\lambda}{(n+1)\omega_n^2}
 =1-\frac{4m^2}{\omega_n^2}\le1 .
 \label{eq:bounds}
\end{equation}
At every root $C_{xy}>0$ and $dk_j/d\lambda=C_{xy}/(\partial_k L_\lambda)$. Since $L_\lambda$ starts negative, increasing $\lambda$ moves odd roots up and even roots down. No two moments share a threshold zero.

Equation~\eqref{eq:bounds} tests the assignment without prior knowledge of $m$ or $B$. Agreement cannot establish single-channel dominance. An unpolarized admixture $R\to\zeta R+(1-\zeta)\mathbf{1}/3$ simply rescales $L_\lambda$ by $0<\zeta(k)\le1$.

\textit{Angular zeros in a thermal plasma.}---We take a collisionless two-flavor plasma at $T=160$ MeV, zero chemical potentials, $m_u=m_d=5$ MeV and $|eB_0|=0.091125~\mathrm{GeV}^2$. Summing $q\bar q\to\gamma^*$, $q\to q\gamma^*$ and $\bar q\to\bar q\gamma^*$ in the one-loop dilepton rate \cite{McLerranToimela} gives
\begin{equation}
 S_{ij}\propto\int d^3q\,dM\,
 {\cal A}(M,\bm q)\frac{n_B(q^0)}{M q^0}\rho^\star_{ij}(q^0,\bm q),
 \label{eq:fold}
\end{equation}
where $\rho^\star_{ij}$ is the real symmetric projection of the electromagnetic spectral tensor onto the pair rest-frame axes. The measure $d\nu_c$ includes phase space, thermal factors and $\mathcal A$ (cuts and mass resolution). We use $dq^0/dM=M/q^0$ and bin in $\omega=\sqrt{M^2+k^2}$ at fixed $k$, neglecting $m_\ell$ above the lepton threshold \cite{SM}.

At ideal resolution the threshold singularity contributes $O(\sqrt h)$ to the first bin of width $h$, while a smooth background contributes $O(h)$. We label each channel by flavor and level indices. For $b_d=|eB|/3$, odd $n$ and $0<16n m^2/(2b_d)<1$, only $d(n,n)$ opens at this order. For even $n$, $u(n/2,n/2)$ opens simultaneously \cite{SM}.

To suppress the background we take a second difference of the unnormalized tensors $S_j$ in $[\omega_n+jh,\omega_n+(j+1)h]$. With $Y_{\rm tot}=\sum_{j=0}^2\tr S_j$ we define
\begin{align}
 U&=S_0-2S_1+S_2,\nonumber\\
 f_\lambda&=\frac{U_{xx}-U_{zz}-\lambda(U_{xx}-U_{yy})}{Y_{\rm tot}} .
 \label{eq:upper}
\end{align}
A smooth spectrum $\mathcal T$ gives $U=h^3\mathcal T''(\omega_n)+O(h^4)$. The threshold contribution remains of order $\sqrt h$. A simple zero shifts by $O(h)$ from the opening channel and $O(h^{5/2})$ from a smooth background \cite{SM}.

At $\omega_3\simeq0.854$ GeV we scan $k=1,\ldots,853$ MeV in $1$ MeV steps. For $h=0.25$ MeV at ideal resolution each moment has six zeros and gives $|eB|\simeq0.091~\mathrm{GeV}^2$ [Fig.~\ref{fig:d33} (upper left)].

Mass smearing can itself generate a zero. For a Gaussian response of width $\sigma_M$ let $r=\sigma_M\sqrt{\omega_n^2-k^2}/(h\omega_n)$. With the first bin shifted by $\delta h$, the leading threshold term at fixed $r,\delta$ is proportional to $\sqrt h\,g_\delta(r)$, where
\begin{equation}
 g_\delta(r)=\int_0^\infty dv\sum_{j=0}^3 c_j\,
 \Phi\left(\frac{j+\delta-v^2}{r}\right).
 \label{eq:response}
\end{equation}
Here $\Phi$ is the standard normal cumulative distribution and $(c_0,c_1,c_2,c_3)=(-1,3,-3,1)$. The response factor $g_0$ vanishes at $r\simeq0.69$ for every $\lambda$. A polarization zero moves with $\lambda$ \cite{SM}.

For $h=0.25$ MeV and $\sigma_M=0.225$ MeV, all three moments have an extra crossing near $0.55$ GeV. Increasing $\sigma_M$ to $0.25$ MeV leaves five, five and seven crossings for $\lambda=-1,0,1/2$, respectively [Fig.~\ref{fig:d33} (upper right)].

At $h=0.50$ MeV all six crossings survive, yet the sum rules fail [Fig.~\ref{fig:d33} (lower left)]. For $d(3,3)$ the field estimate is $\mathcal B_\lambda=\sum_j k_j^2(\lambda)/16$. Even at ideal resolution $\mathcal B_{1/2}=0.09133~\mathrm{GeV}^2$ exceeds the bound $\omega_3^2/8\simeq0.09114~\mathrm{GeV}^2$, implying $m^2<0$ for this assignment.

At $\sigma_M=0.25$ MeV adding all other channels to $d(3,3)$ changes $(\mathcal B_{1/2}-\mathcal B_{-1})/|eB_0|$ from $-0.006\%$ to $+1.18\%$. The last helicity and field-axis zeros shift by $-4.9$ and $+5.6$ MeV, accounting for $99\%$ of the difference \cite{SM}.

Resolving individual zeros is demanding. The last zero of $3r_x-1$ in Fig.~\ref{fig:states} lies below dimuon threshold ($M\simeq192$ MeV). The one-loop $d$-quark pole half-width of $17.5$ MeV at $n=3$, $p_z=0$ and $\alpha_s=0.1$ far exceeds these bin widths \cite{Ghosh,GhoshRate,SM}.

\textit{Angular moments in a finite bin.}---Let $N_\lambda=(\tr s)L_\lambda$ and $M_*^2=\omega_n^2-k^2$, with stars denoting threshold values. For $0<k<\omega_n$, Eq.~\eqref{eq:rule} gives
\begin{align}
 s_{xx}-s_{yy}&=\frac{2ue^{-u}[L_{n-1}^{1}]^2}{n\omega^2}(8nb-k^2),\nonumber\\
 \frac{N_\lambda}{\gamma}-N_\lambda^*&=
  \frac{2ue^{-u}[L_{n-1}^{1}]^2}{n\omega_n^2}(M^2-M_*^2).
 \label{eq:order}
\end{align}
\begin{figure}[!t]
\centering
\includegraphics[width=.98\columnwidth]{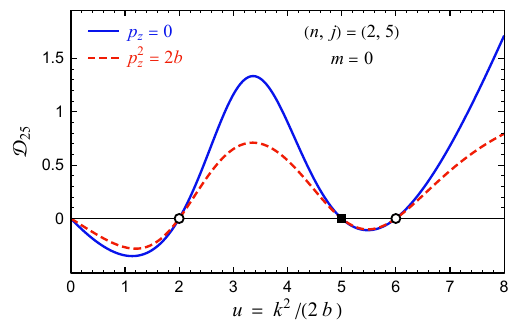}
\caption{Annihilation between levels $(2,5)$ in the chiral limit. The zeros of $\mathcal D_{25}=(\omega^2s_{xx}-M^2s_{yy})/(M^2\tr s)$ coincide for $p_z^2=0$ and $2b$. The first and third zeros (circles) have mean $u=4$. The second (square) lies at $u=5$.}
\label{fig:unequal}
\end{figure}

Since $L_{n-1}^1$ enters squared, $C_{xy}$ for a single $(n,n)$ channel can change sign only from positive to negative at $k^2=8nb=4n\overline{k^2}_\lambda/(n+1)$ for any nonnegative mass weight. At fixed $k$, $L_\lambda$ can change only from negative to positive with increasing mass, even for Gaussian smearing of constant width \cite{SM}.

For $u,d$ quarks the smallest reversal momentum is $\sqrt{8|eB_0|/3}=0.493$ GeV. Below it all equal-level mixtures give $C_{xy}\ge0$ since the lowest level carries no transverse current.

Consider a $40$ MeV bin above $\omega_3$ with $\sigma_M=20$ MeV [Fig.~\ref{fig:d33} (lower right)]. The full spectrum gives $C_{xy}=-0.090$ at $k=0.2$ GeV and $+0.086$ at $0.4$ GeV. Removing $u(1,2)$ and $u(2,1)$ annihilation gives $+0.036$ and $+0.026$. Over $150\le k\le250$ MeV we find $C_{xy}=-0.0855$. Since $|C_{xy}|\le1$, unequal-level annihilation and scattering together account for at least $8.55\%$ of the yield \cite{SM}.

To constrain annihilation alone, we need a moment for which scattering has a definite sign. The boost factor in $s_{xx}$ suggests forming $\omega^2s_{xx}-M^2s_{yy}$. At full angular acceptance, $T_i=2-5\hat\ell_i^2$ satisfies $\langle T_i\rangle_\Omega=r_i$. For one $(n,n)$ channel at fixed $k$ and any nonnegative weight $W$ in the true mass, Eq.~\eqref{eq:rule} gives
\begin{align}
 D_W&\equiv\langle W[M^2(T_x-T_y)+k^2 T_x]\rangle\nonumber\\
 &=8nb\langle WT_x\rangle.
 \label{eq:weighted}
\end{align}
Equal-level mixtures therefore give $D_W\ge0$. For a compactly supported $C^2$ window $W(x)$ in reconstructed mass $x$, a Gaussian response of known constant width, independent of the angles, allows us to replace $M^2W$ by $Q_W=(x-\sigma_M^2\partial_x)^2W$ in expectation \cite{SM}. Sharp cuts require separate treatment.

\textit{Annihilation and scattering.}---For $j=n+\ell$ with $n,\ell\ge1$, the squared overlaps cancel in this combination, leaving their interference. For annihilation, $E_a^2=m^2+p_z^2+2ab$, $\omega=E_n+E_j$ and
\[
 \omega^2s_{xx}-M^2s_{yy}=-\frac{4b\sqrt{nj}\,M^2}{E_nE_j}A_{jn}D_{jn} ,
\]
where $A_{jn}$ and $D_{jn}$ are spin-flip overlaps. Their product is a positive multiple of $e^{-u}u^\ell P_n Q_{n-1}$, with $P_n=L_n^{\ell-1}$ and $Q_{n-1}=L_{n-1}^{\ell+1}$ \cite{SM}. Since $uQ_{n-1}=-\ell P_n'-nP_n$, one zero of $Q_{n-1}$ lies between consecutive zeros of $P_n$. All are timelike at threshold.

At fixed $b$ the sign is independent of $p_z$ [Fig.~\ref{fig:unequal}]. For an isolated channel and negligible lepton mass, $D_W$ changes sign $2n-1$ times if the scan covers all positive roots with nonzero weighted yield. In order of increasing $k$, odd and even roots belong to $P_n$ and $Q_{n-1}$, respectively. For $n\ge2$ their mean squared momenta are
\begin{equation}
 \mu_{\rm odd}=2b(j-1),\qquad \mu_{\rm even}=2bj ,
 \label{eq:odd}
\end{equation}
since the roots of $L_a^\alpha$ have mean $a+\alpha$. Thus $N$ crossings give $n=(N+1)/2$, $2b=\mu_{\rm even}-\mu_{\rm odd}$ and $j=\mu_{\rm even}/(2b)$. For $n=1$ the sole zero fixes only $b(j-1)$.

For $n=2$, $k_1^2$ and $k_3^2$ have variance $(2b)^2(j-1)$. Eliminating $b$ and $j$ gives~\cite{SM}
\begin{equation}
 k_2^2=\frac{k_1^4+k_3^4}{k_1^2+k_3^2}.
 \label{eq:triplet}
\end{equation}

At ideal resolution a single $0.50$ MeV bin above the $d(2,5)$ threshold gives one crossing. The second difference of the bin-integrated numerators has three zeros. The middle one lies $2.33$ MeV below the $551.04$ MeV predicted by the outer two. Omitting $d(1,7)$ and $d(7,1)$, whose threshold lies $1.1$ MeV lower, reduces the discrepancy to $0.11$ MeV (Fig.~S3 \cite{SM}).

For $q_j\to q_n\gamma^*$ the positive-energy projector replaces the negative-energy one. The interference changes sign and $\omega=E_j-E_n$. For both quarks and antiquarks,
\begin{equation}
 \omega^2s_{xx}-M^2s_{yy}=+\frac{4b\sqrt{nj}\,M^2}{E_nE_j}A_{jn}D_{jn}\ge0 .
 \label{eq:scatter}
\end{equation}
Timelike scattering requires $u<(\sqrt j-\sqrt n)^2$, below the first root of $P_n$, which is at least $(\sqrt{j-1}-\sqrt{n-1})^2$ \cite{SM}. Thus $A_{jn}D_{jn}>0$ for $k>0$ throughout the cut. For $n=0$ one overlap vanishes in both processes.

Consequently $D_W<0$ requires annihilation between distinct excited levels. Since $M^2C_{xy}+k^2r_x\ge-M^2$, the fraction of the $M^2W$-weighted yield from these channels is at least $-D_W/\langle M^2W\rangle$. This bound requires no field estimate and does not apply to the three-bin difference.

In the $40$ MeV bin at $k=0.2$ GeV, a smooth weight gives a lower bound of $7.52\%$. The calculated fraction is $57.1\%$. At $0.4$ GeV these channels still supply $53.1\%$ of the weighted yield although $D_W>0$ \cite{SM}. Averaging the rates uniformly over $0.7<|eB|/|eB_0|<1.3$ at fixed window also makes $D_W$ positive at $0.2$ GeV \cite{SM}.

\textit{Discussion.}---The same oscillator overlap that fixes the zeros of $C_{xz}$ determines the bare density weight for the $-n\to n$ transition in monolayer graphene \cite{Graphene},

\begin{equation}
 W_n(u)=\tfrac14 D^2(u),\qquad s_{xx}-s_{zz}=-4W_n''(u),
 \label{eq:graphene}
\end{equation}
where $p_z=0$, $u=q^2\ell_B^2/2$ and $\ell_B=\sqrt{\hbar/(e|B|)}$. The $2n$ inflection points in $q^2$ have mean $2(n+1)/\ell_B^2$. Extraction requires separating degenerate transitions and correcting for screening and probe response \cite{Wehmeier,SM}.

For dileptons, an isotropic background leaves the zeros of $L_\lambda$ unchanged but contributes $k^2/3$ to the angular average of $M^2(T_x-T_y)+k^2T_x$. It can therefore shift the zeros of $D_W$. For a common unknown rotation about $x$, the $x$ moment and the smaller eigenvalue of the weighted $yz$ tensor still give a conservative lower bound \cite{SM}.

At $B_0$ and $k=0.2$ GeV the $40$ MeV bin gives $D_W=-0.0246~\mathrm{GeV}^2$ with a standard error of $0.0113~\mathrm{GeV}^2$ for $10^4$ independent pairs at full acceptance \cite{SM}. Applying the bound to heavy-ion collisions would require accounting for the space-time evolution of the plasma, other emission sources \cite{Wu,Churchill,GhoshRho,Hadron}, field fluctuations \cite{Bloczynski} and angular acceptance \cite{SM}.

In summary, the helicity and field axes yield the same mean $k^2$ at equal-level thresholds. For an isolated channel $j>n\ge2$, the alternating zeros fix both indices and $b$. Overlapping thresholds can preserve the number of zeros while violating the sum rules. The timelike scattering cut, however, ends below the first node of the interference term. At one loop, a negative $D_W$ thus sets a lower bound on the weighted yield fraction from annihilation between distinct excited levels.

\begin{acknowledgments}
This work was supported by the National Natural Science Foundation of China (NSFC) under Grants No.~12675170 and No.~12635010, and by the Anhui University of Science and Technology under Grant No.~YJ20240001. We thank ChatGPT (OpenAI) for assistance with code development and manuscript writing.
\end{acknowledgments}

\onecolumngrid
\clearpage
\setcounter{equation}{0}
\setcounter{figure}{0}
\setcounter{table}{0}
\renewcommand{\theHequation}{S\arabic{equation}}
\renewcommand{\theHfigure}{S\arabic{figure}}
\renewcommand{\theHtable}{S\arabic{table}}
\setlength{\tabcolsep}{6pt}
\fontsize{10.95pt}{13.6pt}\selectfont
\setlength{\parindent}{1em}
\setlength{\parskip}{2pt}
\setlength{\emergencystretch}{1.0em}
\renewcommand{\theequation}{S\arabic{equation}}
\renewcommand{\thefigure}{S\arabic{figure}}
\renewcommand{\thetable}{S\arabic{table}}
\newcommand{\GeV}{\,\mathrm{GeV}}
\newcommand{\MeV}{\,\mathrm{MeV}}
\newcommand{\ks}{k_{\perp B}}
\newcommand{\Cxy}{C_{xy}}
\newcommand{\sectionhead}[1]{\bigskip\par\noindent{\large\bfseries #1}\par\smallskip}

\begin{center}
{\Large\bfseries Supplemental Material for\\[2pt]
Sum Rules for Virtual-Photon Polarization\\ at Landau-Level Thresholds\par}
\vspace{6pt}
Xinyang Wang\\
{\small Center for Fundamental Physics, School of Mechanics and Optoelectronic Physics,\\
Anhui University of Science and Technology, Huainan, Anhui 232001, China}
\end{center}

\sectionhead{I. Pure polarization states and the one-sided threshold limit}
For $n>0$ let $H_n=m\tau_z+\tau_x(p_z\sigma_z+t\sigma_x)$ and $P_\pm=(1\pm H_n/E)/2$. The Pauli matrices $\tau_i$ and $\sigma_i$ act on Dirac blocks and spin, respectively. At $u=k^2/(2b)$ the currents are, up to phases,
\[
 (J^x,J^y)=e^{-u/2}\sqrt{u/n}\,L_{n-1}^{1}\tau_x(\sigma_y,\sigma_x),
 \qquad J^z=e^{-u/2}\tau_x\operatorname{diag}(L_n,-L_{n-1}).
\]
Since $\{J^x,H_n\}=0$, $\tr(P_+J^xP_-J^{x\dagger})=2ue^{-u}[L_{n-1}^{1}]^2/n$ before the boost. The $z$ trace gives
\[
 E^2s_{zz}=e^{-u}\left\{m^2[(L_n)^2+(L_{n-1})^2]+nb(L_n+L_{n-1})^2\right\}
 =\tfrac12m^2D^2+2(m^2+t^2)(D')^2 ,
\]
with $D$ from Eq.~(2) of the Letter. At $m=p_z=0$ the Christoffel--Darboux identity gives
\begin{equation}
 \tr s=2e^{-u}\left\{\frac{u}{n}[L_{n-1}^{1}]^2+L_n L_{n-1}\right\}=\frac{2e^{-u}}{n}\sum_{j=0}^{n-1} [L_j(u)]^2,\qquad
 \frac{s_{xx}}{\tr s}=
 \frac{u(1-u/4n)[L_{n-1}^1(u)]^2}{\sum_{j=0}^{n-1}[L_j(u)]^2}.
\end{equation}
Since $L_0=1$, the trace stays positive at all zeros in Fig.~1 (left). For an independent proof of interlacing, take the Cartesian basis $e_i$, $J_-=\sum_{i=1}^{n-1}i(e_i+e_{i+1})(e_i+e_{i+1})^T$ and $J_+=J_-+2ne_ne_n^T$. The recurrence gives $\det(uI-J_\pm)=(-1)^n n![L_n\pm L_{n-1}]$. The spectra strictly interlace since every eigenvector has a nonzero last component. The largest row sum of $J_+$ is $4n-2$. At positive zeros of $D$, $s_{zz}=2e^{-u}(L_n)^2(m^2+2nb)/E^2>0$. At zeros of $D'$, with $w=u/(4n)$, $\eta=m^2/(2nb)$ and $\xi=p_z^2/(2nb)$,
\begin{equation}
 (s_{xx},s_{yy},s_{zz})\ \propto\ (1-w+\eta+\xi,\ \eta+\xi,\ w\eta).
\end{equation}
Thus a zero of $D'$ gives pure longitudinal polarization only for $m=p_z=0$ ($u=2$, $M=k$ for $n=1$). Independent oscillator integrals and four-component traces through $n=12$ test 78 longitudinal and 66 field-polarized roots as well as generic momenta.

We take $|eB_0|=0.091125\GeV^2$. At fixed $m>0$ remove broadening before taking the one-sided limit. For a pair with transverse masses $\mu_1,\mu_2$ and $\omega_0=\mu_1+\mu_2$, a smooth integrand $g_{ij}(p_z)$ including the spin tensor gives
\begin{equation}
 \int_{\omega_0\le E_1+E_2\le\omega_0+h}dp_z\,g_{ij}(p_z)
 =2\sqrt{2\mu_1\mu_2 h/\omega_0}\,g_{ij}(0)+O(h^{3/2}).
\end{equation}
A scattering cut ending there has zero support above the edge. For any other fixed open channel the integral is $O(h)$. To control the infinite scattering sum, use $p_z^2=(\mu_2^2-\mu_1^2)^2/(4\omega^2)+\omega^2/4-(\mu_1^2+\mu_2^2)/2$. On a compact timelike interval, $|\Delta p_z|\le\sqrt{|\Delta p_z^2|}$ on each half-axis bounds the integration length by $\sqrt h$ times a polynomial in the larger transverse mass. Oscillator overlaps are bounded and the emission factor decays exponentially in that mass. Dominated convergence gives $o(\sqrt h)$ for the remaining scattering sum. Only after this limit do we take the chiral limit.

\textit{Scope.} Sections II--VIII treat angular zeros near threshold, Sec.~IX the graphene relation and Secs.~X--XIV finite bins, including the scattering bound and sideband test in Sec.~XIII.
\newpage
\sectionhead{II. Extracting the singular coefficient of the inclusive tensor}
\textit{Finite mass.} At fixed $k$ and $B$ in the frame $q_{\parallel B}=0$, use $D_x=-2DD''$ and $D_z=2(D')^2$ from Eq.~(4) of the Letter. With $w=u/(4n)$ and $\eta_n=m^2/(2nb)$, Eq.~(3) gives for one channel
\begin{equation}
 s_{xx}-s_{yy}=\frac{t^2}{E^2}D_x,\qquad
 s_{zz}=\frac{t^2}{E^2}\left[(1+\eta_n)D_z+\frac{\eta_n w}{1-w}D_x\right].
\end{equation}
For a tensor $S$ define $\Delta=S_{xx}-S_{yy}$, $X=(1+\eta_n)\Delta$, $Z=S_{zz}-\eta_n w\Delta/(1-w)$ and $\mathcal P=X/(X+Z)$ for $0<w<1$. For one channel $(X,Z)=\gamma(D_x,D_z)$ before integration. Common weights cancel if $X+Z\ne0$. This reconstructs the chiral fraction. At finite mass $\mathcal P=1$ does not imply a pure state.

\textit{Angular zeros.} At fixed $k,B$ and $q_{\parallel B}=0$, let $\omega_n=2E(0)$ and $\gamma=\omega_n^2/\omega^2$. Since $s_{xx}-s_{yy}$ scales as $\gamma$, Eq.~(3) of the Letter gives, for $N_\lambda$ of Sec.~VI,
\[
 (\omega_n^2-k^2)s_{xx}-M^2[s_{zz}+\lambda(s_{xx}-s_{yy})]
 =M^2\gamma\,N_\lambda(s)\big|_{p_z=0}.
\]
For a nonzero common integral, true-mass weighting preserves the single-channel zeros. Section XIII implements this projection for a calibrated Gaussian response. The top panels and lower left panel of Fig.~2 use Eq.~(11) without the projection. The lower right panel uses a single positive bin.

\textit{Flavor selection.} Write $\epsilon=m^2/(2b_d)>0$ and measure energies in units of $\sqrt{2b_d}$. Squaring $\sqrt{i+\epsilon}+\sqrt{j+\epsilon}=2\sqrt{n+\epsilon}$ and using $\sqrt{(i+\epsilon)(j+\epsilon)}\ge\epsilon$ gives $i+j\le4n$. Squaring again gives $(i-j)^2=8(n+\epsilon)(i+j-2n)$. For odd $n$ with $16n\epsilon<1$, only $d(n,n)$ opens in annihilation at $\omega_n$. Taking $m=0$ first allows other openings, e.g., $(4,16)$ at $n=9$. For $n=2$ put $v=k^2/(2b_d)$. The two diagonal channels in Eq.~(S3) have relative weights $Q_f^2 b_f\tr s$. In the ordered chiral limit we obtain
\begin{equation}
 R=\frac{W_{d22}}{W_{u11}}=\frac{e^{-v/2}}{16}[1+(1-v)^2],
 \qquad r_x^{\rm edge}=\frac{(v/2)(1-v/8)+R r_x^{d22}}{1+R}.
\end{equation}
At $v=3-\sqrt5,2,3+\sqrt5$, the $d$ fractions $r_x^{d22}=1,0,1$ become $0.374,0.717,0.912$ in the inclusive coefficient.

\textit{Nearby thresholds.} For $n=9$, $16n\epsilon<1$ but $d(4,16)$ and $u(2,8)$ open only $4.2$ keV higher and $d(1,25)$ opens $27$ keV higher. With ideal resolution, $\mathcal P[U]$ lies on the expected side of $1/2$ at 10 of the 17 chiral extrema for $h=0.25\MeV$ and at all 17 for $h=1$ keV.

\textit{One-sided differences.} Write $S(h)$ for the upper integral from the edge to $h$ above it. Then $U=3S(h)-3S(2h)+S(3h)$. For a differential background with two bounded derivatives this cancels its integrated $h$ and $h^2$ terms. Equation (S3) gives the surviving $\sqrt h$ coefficient. The whole selected contribution, including its higher powers in $h$, has $X:Z=D_x:D_z$. Thus the errors in $\mathcal P$ due to the smooth background are $O(h^{1/2}),O(h^{3/2}),O(h^{5/2})$ for $S_0,S_0-S_1,U$, respectively. With a finite Landau cutoff the argument holds at an isolated opening.

For the infinite sum the leading limit follows as in Sec.~I. For the stated rational $\epsilon=p/q=1/2430$ the power counting also holds. At the edge, with $\hat p_z=p_z/\sqrt{2b_d}$,
\begin{equation}
 \hat p_z^2=\frac{(i-j)^2-8(n+\epsilon)(i+j-2n)}{16(n+\epsilon)} .
\end{equation}
A nonzero value has magnitude at least $1/[16(qn+p)]$. For $i,j\le(h/\sqrt{2b_d})^{-1/4}$ the change over three bins is bounded by a constant times $(1+i+j)^2 h/\sqrt{2b_d}$ and tends uniformly to zero. Noncoincident cuts thus admit an expansion with polynomially bounded derivatives times a Boltzmann factor. The complementary thermal tail is smaller than any power of $h$. A cut ending at $\omega_n$ has no support in ideal bins above it. At fixed nonzero $\sigma_M/h$ it can contribute at order $\sqrt h$ (Sec.~VII).
\newpage
\sectionhead{III. Angular zeros and polarization fractions at the $d(3,3)$ threshold}
We use $B_0$, $m=5\MeV$, $T=160\MeV$, $q_{\parallel B}=0$ and zero chemical potentials. The $d(1,6)$ threshold lies $3.6\MeV$ below $\omega_3$. The $d(0,12)$ and $u(0,6)$ thresholds lie $5.0\MeV$ above it. For energy edges $a,b$ we apply the Gaussian mass response between $\sqrt{a^2-k^2}$ and $\sqrt{b^2-k^2}$. We hold the bin edges fixed when varying the field.

\textit{Angular zeros.} For the ideal curve in Fig.~2 (upper left) we refine sign brackets of $U_{xx}-U_{zz}$ on a $1\MeV$ grid by thermal integration. The six momenta are about $103$, $224$, $344$, $472$, $621$, and $818\MeV$. At threshold Eq.~(6) of the Letter gives, for all $2n$ roots,
\[
 b=\frac{\sum_{j=1}^{2n}k_j^2}{4n(n+1)},\qquad
 b=\frac12\left[\frac{\prod_{j=1}^{2n} k_j^2}{2(n!)^2}\right]^{1/(2n)}.
\]
For $d$ quarks $|eB|=3b$. Both formulas are approximate for finite bins with several open channels.

\begin{table}[!ht]\centering
\caption{Upper bins with $h=0.25\MeV$, $\sigma_M=0$ (left of the vertical rule), and two bins straddling the edge with $h=1\MeV$, $\sigma_M=0.5\MeV$ (right). $A$ denotes $A_{xz}$. Removing $d(3,3)$ changes both numerator and denominator. The last column gives the constant polarization difference that gives $A=0$ with all yields held fixed.}
\begin{tabular}{rrrr|rrr}\toprule
$k$ (GeV)&$r_x(S_0)$&$\mathcal P[S_0-S_1]$&$\mathcal P[U]$&$A$&$A_{\rm rem}$&$-B_i/f_i$\\ \midrule
0.173&0.404&0.975&0.999&0.0301&0.0057&$-0.22$\\
0.278&0.178&$-0.013$&$-0.001$&$-0.0067$&0.0103&$-0.60$\\
0.412&0.437&0.944&0.997&0.0195&0.0055&$-0.37$\\
0.536&0.446&0.036&0.001&$-0.0175$&$-0.0023$&0.15\\
0.728&0.444&0.986&1.000&0.0143&$-0.0050$&0.25\\
\bottomrule\end{tabular}
\end{table}
\textit{Polarization fractions.} Table~S1 uses the five pure-state momenta of the chiral threshold. In Fig.~S1 (left), the maximum deviations from the chiral fraction over $0.1$ to $0.8\GeV$ are about $0.057$, $0.005$, and $0.003$ for $\mathcal P[S_0-S_1]$, $U_{xx}/\tr U$, and $\mathcal P[U]$, respectively. Most of the improvement here comes from background subtraction.

\textit{The two-bin test.} In bins immediately above and below the threshold, put $A_{xz}=(N^+_{xz}-N^-_{xz})/(Y^++Y^-)$, $N_{xz}=S_{xx}-S_{zz}$, $Y=\tr S$. With the other channels and all yields fixed, replacing the $d(3,3)$ angular distribution by one with the same $c=r_x-r_z$ in both bins gives $A_i=B_i+cf_i$ at momentum $i$. Here $B_i$ is the remaining signed numerator divided by the full yield and $f_i=(Y_{33}^+-Y_{33}^-)/(Y^++Y^-)>0$. The second and fifth entries in the last column impose incompatible inequalities on a constant $c$. A mixed state, however, can give the same signs. For $H=\mathrm{diag}(1/2,1/2,0)$ we have $X[H]=Z[H]=0$. Replacing the normalized channel tensor $R$ by $0.8R+0.2H$ leaves its $\mathcal P$ unchanged wherever defined. The five inclusive values of $10^3 A$ become $(28,-1.7,18,-13,12)$. The full angular distributions distinguish the two cases.

For momentum half-widths $10,25,50\MeV$ the second $A$ is approximately $-0.0066,-0.0057,-0.0027$. For fixed $k$ and uniform field half-widths of $0.1\%$ and $0.5\%$ about $B_0$ it becomes $-0.0051$ and $+0.0068$, respectively. We vary one averaging prescription at a time.

With full angular coverage, $V=-5\,{\rm sgn}(\omega_{\parallel,{\rm rec}}-\omega_3)(\hat\ell_x^2-\hat\ell_z^2)$ has mean $A$ and $\langle V^2\rangle=20(2+r_y^{\rm sum})/7$, where $r_y^{\rm sum}=(S_{yy}^++S_{yy}^-)/(Y^++Y^-)$. At the second momentum and $25\MeV$ half-width, $9\,{\rm Var}(V)/A^2\simeq1.8\times10^6$ independent pairs would give a nominal three-standard-deviation separation from zero at a preassigned point, before detector effects and backgrounds.
\newpage
\sectionhead{IV. Mass response, lepton threshold and pole widths}
\textit{True mass range.} In Eq.~(10) of the Letter the physical lower limit is $2m_\ell$. For true mass $M$, the bin probability is the integral of the response over the reconstructed mass interval $[a,b]$. We use a Gaussian with mean $M$ and constant standard deviation $\sigma_M$, independent of the decay angles. For the thermal calculation in Fig.~2 we restrict the true-mass integration to $[a-9\sigma_M,b+9\sigma_M]$ above the physical threshold. In the broad scan the smallest retained mass is about $119\MeV$. We neglect the electron mass within the retained range. Taking the massless limit down to $M=0$ in the presence of an infinite Gaussian tail would leave a logarithmic endpoint for nonzero real-photon transverse emission.

\textit{Lepton mass.} For $\beta_\ell^2=1-4m_\ell^2/M^2$, the decay distribution is proportional to $1-\beta_\ell^2\hat\ell_i R_{ij}\hat\ell_j$. With $T_i=2-5\hat\ell_i^2$, integrating at fixed mass gives
\[
 \langle T_i\rangle_\Omega=c_\ell r_i+(1-c_\ell)/3,\qquad
 c_\ell=\frac{2\beta_\ell^2}{3-\beta_\ell^2}.
\]
The analyzing power $c_\ell$ is positive above threshold. It can be included in the common positive weight for sign tests of polarization differences. The normalization of the moments and the statistical estimates below use $c_\ell=1$ unless indicated.

\textit{Pole model.} To estimate sensitivity to damping we use spin-averaged one-loop widths \cite{SM:Ghosh,SM:GhoshRate}. Each pole of sign $s$ is represented by the Lorentzian $L_\Gamma(v)=\Gamma/[\pi(v^2+\Gamma^2)]$. For a pair of poles we integrate
\[
 \int d\epsilon\,[n_F(\epsilon)-n_F(\epsilon+\omega)]
 L_{\Gamma_n}(\epsilon-sE_n)L_{\Gamma_{n'}}(\epsilon+\omega-tE_{n'}).
\]
The three prescriptions for the longitudinal current are $(\omega J^x-kJ^0)/M$, $MJ^x/\omega$ and $MJ^0/k$. They agree on the free mass shell. A width alone does not fix the off-shell vertex.

\textit{The $d(3,3)$ threshold.} We apply the pole model above to both bins of Sec.~III at $B_0$, $h=1\MeV$, $\sigma_M=0.5\MeV$. We retain the free energies, replace the block with both Landau indices $\le N$, and keep its free complement. All four pole-sign combinations enter. We tag only the negative-to-positive $d(3,3)$ term. At $\alpha_s=0.1,0.2$ the single-pole half-widths at $p_z=0$ are about $17.5,35\MeV$. For $N=18,20,24,26,27,30$ and all three currents the third value of $A_{xz}$ lies between $-6.87\times10^{-4}$ and $-2.94\times10^{-4}$. With the projected bare current, $N=30$ and $\alpha_s=0.2$, the five values of $10^3 A_{xz}$ are $(0.080,-0.255,-0.575,-0.761,-2.251)$. Removing the tagged term leaves all 180 signs unchanged.

We integrate the pole contribution on a common mass interval with 64 Gauss nodes and 16 per longitudinal panel through $6\GeV$. Changing these orders to 48 and 10 and thinning the width grid changes the third value by at most $1.6\times10^{-6}$. The free sum uses a $4.8\GeV$ thermal cutoff and 76 nodes. Its moments agree with Sec.~III to $2\times10^{-14}$. The free complement contributes less than $0.57\%$ of the paired yield. Regions with at least one $\Gamma_n\ge E_n$ contribute up to $5.82\%$. These tests are conditional on the pole ansatz and the retained momentum range. There is no consistent self-energy and vertex resummation.

This model concerns the two-bin $A_{xz}$ of Sec.~III. The calculation in Fig.~2 is collisionless. The numerical archive contains separate field, vertex and acceptance studies at a different threshold.
\newpage
\sectionhead{V. Finite bin widths and mass resolution}
\begin{figure}[!ht]
\centering
\includegraphics[width=.94\linewidth]{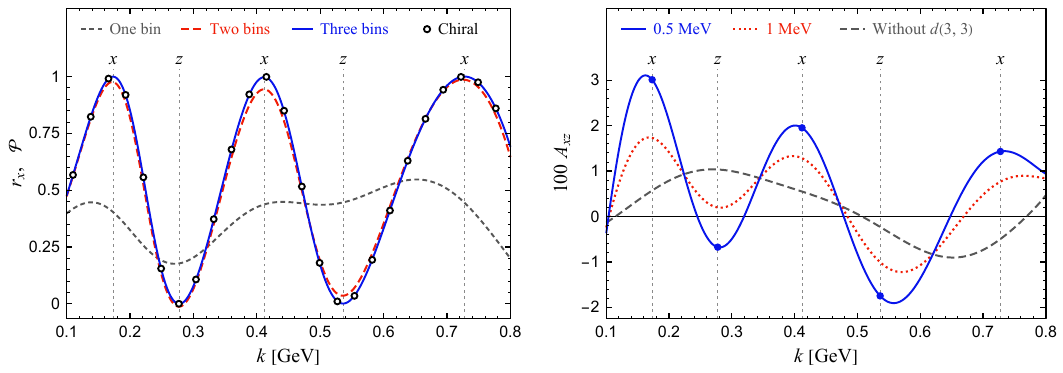}
\caption{Angular observables at the $d(3,3)$ threshold. The vertical lines mark the pure polarizations in the chiral limit. The left panel shows first-bin $r_x$, $\mathcal P[S_0-S_1]$ and $\mathcal P[U]$ in ideal upper bins of width $0.25\MeV$. Circles show the chiral result. The right panel gives $100A_{xz}$ in two bins of width $1\MeV$ straddling the threshold. Labels give $\sigma_M$. The dashed curve omits $d(3,3)$ at $\sigma_M=0.5\MeV$.}
\end{figure}
\textit{Mass resolution.} Let the first bin start at $\omega_3+\delta h$ and set $r=\sigma_M\sqrt{\omega_3^2-k^2}/(h\omega_3)$. Linearizing the energy in $M$ at threshold gives a $d(3,3)$ term in $U$ proportional to $\sqrt h\,g_\delta(r)$ for fixed $r,\delta$ as $h\to0$. With $v^2=(\omega-\omega_3)/h$ and the standard normal cumulative distribution $\Phi$, differencing the three bin probabilities gives
\[
 g_\delta(r)=\int_0^\infty dv\sum_{j=0}^3 c_j\Phi[(j+\delta-v^2)/r],\qquad (c_0,c_1,c_2,c_3)=(-1,3,-3,1).
\]
At $\delta=0$, $g_0$ changes sign near $r=0.69$. Put $D=X[U]+Z[U]$. With the full mass response, $D/Y_{\rm tot}$ crosses zero near $k=0.617$ and $0.606\GeV$ for $h=\sigma_M=0.25$ and $0.50\MeV$, respectively. In both cases $X[U]/Y_{\rm tot}$ stays positive there. The resulting poles of $\mathcal P[U]$ are absent from $f_\lambda$, whose denominator is positive.

\textit{Counting statistics.} For the ideal bins of Fig.~S1 (left), $D/Y_{\rm tot}$ ranges from $2\%$ to $4\%$ at the five marked momenta. Let $T_i=2-5\hat\ell_i^2$ and let $\bm x,\bm d$ be the coefficient vectors for $X,D$. For $N$ independent pairs, bin probabilities $p_j$ and weights $w_j=(1,-2,1)_j$, linear error propagation gives
\[
 N\,{\rm Var}(\mathcal P)\simeq
 \frac{\sum_j p_j w_j^2\langle[(\bm x-\mathcal P\bm d)\cdot\bm T]^2\rangle_j}{(D/Y_{\rm tot})^2}.
\]
A standard error of $0.1$ requires roughly $3\times10^5$ to $3\times10^6$ pairs per momentum with full acceptance and known axes. Section III treats the two-bin moment.

For the three-bin moment $f_0$ in Fig.~2, each pair in bin $j$ contributes $V=-5w_j(\hat\ell_x^2-\hat\ell_z^2)$. Averaging over angles as in Sec.~III and then over bins, we obtain
\[
 \langle V\rangle=f_0,\qquad
 \langle V^2\rangle=\frac{20}{7Y_{\rm tot}}\sum_{j=0}^2w_j^2(2Y_j+S_{j,yy}),\qquad Y_j=\tr S_j.
\]
For a known local slope, the error on a zero inferred from one nearby momentum is approximately $\sqrt{{\rm Var}(V)/N}/|df_0/dk|$. For ideal resolution and $h=0.25\MeV$, a $10\MeV$ standard error requires about $7\times10^4$ and $2.4\times10^6$ pairs near the first and last zeros, respectively. Here $N$ is the total over all three energy bins at one momentum point. The estimate assumes full acceptance, known axes and a locally linear $f_0$. A fit to the whole spectrum would use additional information.
\newpage
\sectionhead{VI. Zeros of a family of angular moments}
For $\lambda<1$ let $N_\lambda(s)=(\tr s)L_\lambda=s_{xx}-s_{zz}-\lambda(s_{xx}-s_{yy})$.
In particular, $L_{-1}=3r_x-1$ and $L_{1/2}=(1-3r_z)/2$. Reflection $z\to-z$ gives $R_{xz}=0$ at threshold. For an axis at angle $\theta$ from $x$ toward $z$, put $v=\sin^2\theta$. Then $r_{\bm e}=(1-v)r_x+v r_z$ and $3r_{\bm e}-1=(1-3v)C_{xz}+C_{xy}$. For $v<1/3$ or $v>2/3$ the zeros are those of $L_{1/(3v-1)}$. In the chiral limit Eq.~(4) gives $r_x+r_z=1$, so the fraction varies between $\sin^2\theta$ and $\cos^2\theta$. It crosses $1/3$ only if this value lies strictly between the two limits. At $\theta=\pi/4$ the polar coefficient stays at $-1/3$.

An isotropic contribution $S_j\to S_j+\rho_j(k) I$ with $\rho_j\ge0$ in each bin leaves $N_\lambda(U)$ unchanged since $N_\lambda(I)=0$. It dilutes $f_\lambda$ through $Y_{\rm tot}$ without shifting any zero. An anisotropic source can shift the zeros.

\textit{Root count.} Put $\eta_n=m^2/t^2$, $\xi=p_z^2/t^2$, $\alpha=t^2/E^2$, $\gamma=(1+\eta_n)\alpha$ and $A_\lambda=1-\lambda/(1+\eta_n)$. With $w=u/(4n)$, Eqs.~(2) and (3) of the Letter give
\[
 N_\lambda(s)=\frac{2ue^{-u}}{n}[L_{n-1}^{1}(u)]^2\big[\gamma A_\lambda(1-w)+\alpha\xi\big]-2\gamma(D')^2.
\]
At threshold $N_\lambda=A_\lambda D_x-D_z$. It is negative at the $n$ zeros of $D$ (including the origin) and at $4n$, and positive at the $n$ interlacing zeros of $D'$. This gives $2n$ disjoint sign brackets below $4n$. Different $\lambda$ cannot share a threshold root since $s_{xx}-s_{yy}=\alpha D_x>0$ there. As $\lambda$ increases, the odd-numbered roots move to larger $u$ and the even-numbered ones to smaller $u$.

For fixed $\xi>0$ the interior signs persist. At the timelike boundary $w=1+\eta_n+\xi$, the polynomial identity in Eq.~(S1), valid also for $u\ge4n$, gives
\[
 D_z+D_x=2(D')^2-\frac{2ue^{-u}}{n}(w-1)[L_{n-1}^{1}(u)]^2=\frac{2e^{-u}}{n}\sum_{j=0}^{n-1}[L_j(u)]^2>0.
\]
Thus $s_{zz}\ge\alpha D_z>-\alpha D_x=s_{yy}$ there. Since $s_{xx}=0$, $N_\lambda(s)<0$ at this endpoint too.

\textit{Coefficients.} For $Q=\gamma-\lambda\alpha/2>0$, the coefficients of $u^{2n},u^{2n-1},u^0$ in $(n!)^2e^u N_\lambda(s)$ are $-Q$, $2n[(n+1)Q+1-\gamma]$, $-2\gamma(n!)^2$. The $2n$ brackets exhaust the degree, so each root is simple. Their mean and product obey
\[
 \frac{1}{2n}\sum_j\frac{k_j^2}{2b}=n+1+\frac{\xi}{1+\eta_n-\lambda/2},
 \qquad
 \frac{\prod_j k_j^2}{(2b)^{2n}}=\frac{4(n!)^2}{1+A_\lambda}.
\]
Hence the means coincide at threshold. The product is independent of $p_z$ for each $\lambda$, and independent of $m$ only for $\lambda=0$. As a check, $-2DD'=e^{-u}[(L_n)^2-(L_{n-1})^2]$ gives $N_0(s)=(-2DD')'=-(D^2)''$ at threshold.

\textit{Fixed threshold.} We vary $m$ at fixed $\omega_3^2=4m^2+8|eB|$ in the plasma of Sec.~III. All three $f_\lambda=N_\lambda(U)/Y_{\rm tot}$ have six resolved sign changes at ideal resolution. Here $\mathcal B_\lambda=\sum_j k_j^2(\lambda)/16$ and the $\mathcal B(P_0)$ column gives the field from the product in Sec.~III. All fields are in $\mathrm{GeV}^2$, $m,h$ in MeV. The two ratios $\chi_\pm$ are defined in Eq.~(9) of the Letter.
\begin{center}
\begin{tabular}{rrr|rrrr|rr}\toprule
$m$&$h$&$|eB|$&$\mathcal B_{-1}$&$\mathcal B_0$&$\mathcal B_{1/2}$&$\mathcal B(P_0)$&$\chi_-$&$\chi_+$\\\midrule
5&0.25&0.091125&0.09111&0.09107&0.09105&0.09110&0.9970&0.9986\\
5&0.0625&0.091125&0.09112&0.09113&0.09113&0.09113&1.0002&1.0000\\
30&0.25&0.0906875&0.09304&0.08949&0.08773&0.09026&0.7600&0.8526\\
30&0.0625&0.0906875&0.09067&0.09069&0.09070&0.09069&0.9965&0.9962\\
\bottomrule\end{tabular}
\end{center}
The threshold values of $\chi_\pm$ are $0.9999$ and $0.9951$ for $m=5$ and $30\MeV$, respectively. A finite bin can place $\chi_-$ slightly above unity even at ideal resolution.
\newpage
\sectionhead{VII. Sign changes in the thermal spectrum}
\textit{Window dependence.} At an isolated opening with ideal resolution, finite $h$ shifts a simple zero by $O(h)$ from the selected channel and $O(h^{5/2})$ from a smooth background (Sec.~II). The latter also changes $Y_{\rm tot}$ by a relative $O(\sqrt h)$, which does not shift the zero.

For a differential tensor $\mathcal T$ smoothed by a fixed width, expansion about the lower edge $a$ gives
\[
 U=\int_0^h dx\,\big[\mathcal T(a+x)-2\mathcal T(a+h+x)+\mathcal T(a+2h+x)\big]=h^3\mathcal T''(a)+O(h^4).
\]
The broadened channel and the smooth background then enter at the same order.

\textit{Mass resolution.} For $m=5\MeV$ we find the following sign changes of $f_0$ with a Gaussian mass response. All energies and momenta are in MeV.
\begin{center}
\begin{tabular}{rrcl}\toprule
$h$&$\sigma_M$&Count&$k$ at sign changes\\\midrule
0.25&0.125&6&103, 224, 344, 472, 621, 818\\
0.25&0.225&7&103, 225, 343, 474, 550, 620, 818\\
0.25&0.250&5&103, 225, 343, 473, 818\\
0.50&0.225&6&103, 224, 345, 471, 620, 819\\
0.50&0.250&6&103, 224, 345, 471, 620, 819\\
\bottomrule\end{tabular}
\end{center}
For Sec.~VI and this table we refine sign brackets on the grid $k=1,10,20,\ldots,850,853\MeV$. Raising the quadrature order from 62 to 82 and the cutoff from $5.3$ to $5.8\GeV$ preserves the signs $1\MeV$ on either side of each listed crossing. A grid can miss close roots or tangencies.

The zero of $g_0$ at $r\simeq0.687$ gives a crossing near $551\MeV$ for $\sigma_M/h=0.9$. For $\sigma_M/h=1$ it lies near the fifth angular zero. At $h=\sigma_M=0.25\MeV$ and $k=620\MeV$, the $d(3,3)$ contribution to $f_0$ is $-2.7\times10^{-6}$ while the total is $+4.2\times10^{-5}$ and stays positive from $606$ to $633\MeV$ on the $1\MeV$ grid. Centering the middle bin on $\omega_3$ with weights $(-1,2,-1)$ gives seven crossings for both $\sigma_M=0.225,0.250\MeV$ at $h=0.25\MeV$, the last near $852.5\MeV$.

\textit{Scattering endpoints.} At $m=30\MeV$, the $d(30\to4)$ and $u(15\to2)$ cuts end $0.536\MeV$ above $\omega_3$, in the third bin for $h=0.25\MeV$. Removing the $d$, $u$, or both contributions, including antiparticles, at fixed $Y_{\rm tot}$ moves the last $f_0$ zero from $804.4\MeV$ to $805.3$, $815.7$, or $816.4\MeV$. At $h=0.0625\MeV$ the endpoint is outside the bins and the full result is $816.7\MeV$.

At the same $\omega_3$, take $m=\omega_3/26$ and $|eB|=84m^2$. Then $\epsilon=1/56$ and $16n\epsilon=6/7$. The $d$-quark transverse masses $\mu_i=m\sqrt{1+56i}$ satisfy $\mu_{13}-\mu_0=\mu_{30}-\mu_4=2\mu_3$. Let $A_\pm$ denote the coefficients of $\sqrt h$ in the ideal tensors integrated over width $h$ above and below $\omega_3$, respectively. At fixed $r,\delta$ we obtain $U/\sqrt h\to g_\delta^+(r) A_++g_\delta^-(r) A_-$. Here $g_\delta^+=g_\delta$ of Sec.~V. For $g_\delta^-$ we use $v^2=(\omega_3-\omega)/h$, replacing $-v^2$ by $+v^2$ in the argument of $\Phi$. For $k=810\MeV$, $h=0.025\MeV$ and $\delta=0$, increasing $\sigma_M/h$ from 0 to $0.5$ changes $10^3f_0$ from $4.13$ to $-3.00$, with $g_0^+=0.319$ and $g_0^-=0.164$ at the latter point.

\textit{Bin location.} For $m=5\MeV$, $h=0.50\MeV$ and $\sigma_M=0.25\MeV$, lowering all bin edges by $0.15\MeV$ changes $\delta$ in Eq.~(12) from 0 to $-0.30$. We use the full mass response.
\begin{center}
\begin{tabular}{lrrrrrrrr}\toprule
$k$ (MeV)&1&165&270&378&446&550&730&840\\\midrule
$10^3f_0$ ($\delta=0$)&$-19.30$&7.04&$-4.90$&3.39&2.67&$-5.87$&8.46&$-3.14$\\
$10^3f_0$ ($\delta=-0.30$)&7.51&$-2.28$&0.72&$-0.28$&0.067&$-1.61$&5.34&$-2.23$\\
\bottomrule\end{tabular}
\end{center}
The alternating signs in the last row imply at least seven crossings. The zero of $g_{-0.30}$ at $r\simeq0.442$ gives $k\simeq399\MeV$, inside the new sign bracket from $378$ to $446\MeV$.
\newpage
\sectionhead{VIII. Joint test of the angular moments at finite resolution}
\textit{Sign changes.} For the upper panels and the lower left panel of Fig.~2 we integrate the three bins at $k=1,2,\ldots,853\MeV$ for each of five settings ($\delta=0$, $m=5\MeV$). We locate sign changes of all three moments using the same tensors and no input root positions. Reintegrating the 92 sign brackets at order 82 and cutoff $5.8\GeV$ preserves all endpoint signs. We give counts over the full grid and momenta for $540<k<650\MeV$. All entries except counts are in MeV.
\begin{center}
\begin{tabular}{rrcccccc}\toprule
&&\multicolumn{3}{c}{Sign changes}&\multicolumn{3}{c}{Momenta near the fifth ideal zero}\\
\cmidrule(lr){3-5}\cmidrule(lr){6-8}
$h$&$\sigma_M$&$f_{-1}$&$f_0$&$f_{1/2}$&$f_{-1}$&$f_0$&$f_{1/2}$\\\midrule
0.25&0&6&6&6&600&621&643\\
0.25&0.225&7&7&7&552, 598&550, 620&550, 642\\
0.25&0.250&5&5&7&---&---&622, 640\\
0.50&0&6&6&6&600&621&643\\
0.50&0.250&6&6&6&599&620&642\\
\bottomrule\end{tabular}
\end{center}
In the second row one crossing moves from $598$ to $642\MeV$ with increasing $\lambda$ while another stays near the response zero at $551\MeV$. In the third row only the field axis resolves both crossings.

\textit{Threshold test.} For the three settings with six crossings in each moment we test Eq.~(9). At threshold, $P_0/P_\lambda=(1+A_\lambda)/2$, $\overline{k^2}_\lambda=2b(n+1)$ and $\omega_n^2=4(m^2+2nb)$ give
\[
 R_P\equiv P_0/P_{-1}+2P_0/P_{1/2}=3+(\chi_- -\chi_+)/2,
 \qquad \chi_-=\chi_+=\frac{1}{1+\eta_n}=\frac{4n\overline{k^2}_\lambda}{(n+1)\omega_n^2}\le1 .
\]
A common shift of $\chi_-$ and $\chi_+$ cancels from $R_P$. The correlated estimates $\mathcal B_\lambda$ of Sec.~VI are in $\mathrm{GeV}^2$, and $h,\sigma_M$ in MeV.
\begin{center}
\begin{tabular}{rr|rrr|rrr}\toprule
$h$&$\sigma_M$&$\mathcal B_{-1}$&$\mathcal B_0$&$\mathcal B_{1/2}$&$\chi_-$&$\chi_+$&$R_P$\\\midrule
0.25&0&0.09111&0.09107&0.09105&0.9970&0.9986&2.9992\\
0.50&0&0.09072&0.09107&0.09133&1.0248&1.0194&3.0027\\
0.50&0.250&0.09048&0.09103&0.09155&1.0394&1.0385&3.0004\\
\bottomrule\end{tabular}
\end{center}
The free $d(3,3)$ threshold implies $|eB|\le\omega_3^2/8=0.0911375\GeV^2$. At $h=0.50\MeV$ the lower ends of the six $f_{1/2}$ brackets give $\mathcal B_{1/2}=0.091163$ and $0.091426\GeV^2$ for $\sigma_M=0$ and $0.25\MeV$, respectively. The upper ends of the six $f_{-1}$ brackets give only $0.090831$ and $0.090664\GeV^2$. Thus the two ranges are disjoint at either resolution, independently of the assumed threshold energy. For $d(3,3)$ annihilation alone the last $f_{1/2}$ zero stays within $0.1\MeV$ of $802.5\MeV$ at both resolutions. In the full spectrum it moves from $805.2$ to $808.2\MeV$.

\textit{Sensitivity to the assigned threshold.} Holding the extracted zeros fixed, the smallest increase of the assigned energy that would restore the field-axis bound alone is $\sqrt{8\mathcal B_{1/2}}-\omega_3$. The unrounded estimates give $0.92$ and $1.95\MeV$, respectively. These shifts quantify the sensitivity of the free-particle bound. They leave the two means and the product ratios unchanged. A displacement of the actual quasiparticle poles or a change of bin edges can alter the zeros themselves. The numerical archive illustrates this distinction at the coincident $u(1,1)$ and $d(2,2)$ thresholds. The calculation in Fig.~2 uses free poles throughout.

\newpage
\sectionhead{IX. Interband density response of monolayer graphene}
For neutral noninteracting graphene let $q$ be the in-plane wave number, $\ell_B=\sqrt{\hbar/(e|B|)}$ and $u=q^2\ell_B^2/2$. Suppress common degeneracies. The spinors in one valley are $\psi_{\pm n}=(|n-1\rangle,\pm|n\rangle)^T/\sqrt2$ and $\psi_0=(0,|0\rangle)^T$. Since the diagonal oscillator matrix element is $e^{-u/2}L_j(u)$, the density form factor for $-n\to n$ \cite{SM:Graphene} gives
\[
 W_n(u)=\tfrac14 e^{-u}[L_{n-1}(u)-L_n(u)]^2=\tfrac14 D^2(u).
\]
Equation (18) of the Letter follows from Sec.~VI. The inflection points in $q^2$ of this single-transition weight obey
\[
 \frac{1}{2n}\sum_i q_i^2=\frac{2(n+1)}{\ell_B^2},\qquad
 \prod_i q_i^2=2(n!)^2\left(\frac{2}{\ell_B^2}\right)^{2n}.
\]
\begin{figure}[!ht]\centering
\includegraphics[width=.50\linewidth]{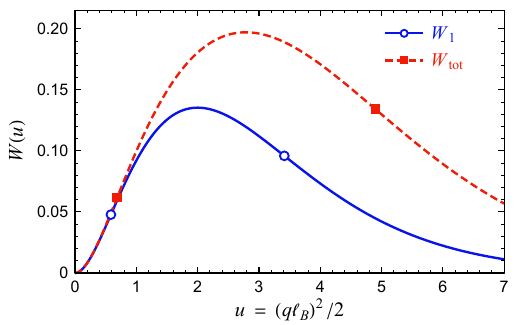}
\caption{Bare density spectral weight at $2E_1$. The solid curve retains $-1\to1$. The dashed curve includes the degenerate transitions $0\to4$ and $-4\to0$. Circles and squares mark inflection points in $q^2$.}
\label{fig:graphene}
\end{figure}
At zero temperature the energies $E_{\pm j}=\pm E_1\sqrt{j}$ allow three interband transitions at $2E_1$. For $0\to j$ and $-j\to0$ the two occupation differences sum to unity for any zero-level filling. Their combined weight is $e^{-u}u^j/(2j!)$. Hence the total at $2E_1$ and its curvature are
\[
 W_{\rm tot}=\frac{e^{-u}}{48}(12u^2+u^4),\qquad
 W_{\rm tot}''=\frac{e^{-u}}{48}\big[(u-2)^4-16u+8\big].
\]
The quartic has a single minimum at $2+\sqrt[3]{4}$. Its two positive roots are $0.6862$ and $4.8960$, with mean $2.7911$. Only the first lies in the chiral timelike interval $0<u<4$ for $n=1$.

Let $I(E)$ be the area of a line in the bare density spectrum $-\operatorname{Im}\Pi_0^R/\pi$ at fixed $q,B$. The only transitions at $E_1$ involve the zero level. Thus $I(E_1)=e^{-u}u/2$ and $I(2E_1)=W_1+e^{-u}u^4/48$. At known $\ell_B$ the two lines give
\[
 W_1(u)=I(2E_1)-\frac{u^3}{24}I(E_1) .
\]
For $u>0$ the ratio $I(2E_1)/I(E_1)=u/2+u^3/24$ requires no differentiation. Both lines must be on a common scale after correcting for screening, the dielectric environment and the probe response.

\newpage
\sectionhead{X. From lepton pairs to a joint test of the zeros}
\textit{Kinematics.} Reconstruct $q=p_++p_-$ and $M^2=q^2$ from the lepton momenta. For a fluid element of four-velocity $u_{\rm fl}$, set $\omega=q\cdot u_{\rm fl}$ and $k=\sqrt{\omega^2-M^2}$. For emission perpendicular to the local field the scan at $\omega_n$ follows $M^2=\omega_n^2-k^2$. In general $k$ differs from the transverse momentum relative to the beam. Let $Z^\mu$ be the unit spacelike vector along the field in the fluid frame, with $q\cdot Z=u_{\rm fl}\cdot Z=0$. The helicity axis is
\[
 X^\mu=\frac{\omega q^\mu-M^2u_{\rm fl}^\mu}{Mk},\qquad
 X^2=Z^2=-1,\qquad X\cdot q=X\cdot Z=0.
\]
In the pair rest frame these vectors define the $x$ and $z$ axes of the Letter. For example, $\hat\ell_x=-2p_+\cdot X/(M\beta_\ell)$ above the lepton threshold. Reversing the field leaves the squared projections unchanged.

\textit{Angular moments.} For full acceptance and $M\gg2m_\ell$, Eq.~(1) of the Letter gives the estimator in a narrow $k$ interval with $N$ pairs in the three bins,
\[
 \widehat f_\lambda=-\frac5N\sum_{a=1}^{N} w_{j(a)}
 \left[(\hat\ell_{a,x}^2-\hat\ell_{a,z}^2)-\lambda(\hat\ell_{a,x}^2-\hat\ell_{a,y}^2)\right],
 \quad (w_0,w_1,w_2)=(1,-2,1).
\]
The bin index $j(a)$ fixes each weight. Taking differences of fitted polar coefficients would miss the yield factors. Since $3\widehat f_0=\widehat f_{-1}+2\widehat f_{1/2}$, two combinations suffice at each $k$. Their zeros occur at different momenta. Resampling the same events for all moments and repeating the root fits retains the correlations.

\textit{Field uncertainty.} For a specified $n$ and $|Q_f|$, write $\bm k_\lambda$ for the $2n$ resolved roots and $\Sigma_{\lambda\mu}$ for their cross-covariance with $\bm k_\mu$. Define $\mathcal D_n=4n(n+1)|Q_f|$. To first order in the root displacements,
\[
 \mathcal B_\lambda=\frac{\bm k_\lambda^T\bm k_\lambda}{\mathcal D_n},\qquad
 {\rm Cov}(\mathcal B_\lambda,\mathcal B_\mu)\simeq
 \frac{4}{\mathcal D_n^2}\bm k_\lambda^T\Sigma_{\lambda\mu}\bm k_\mu .
\]
For an isolated threshold, both $\mathcal B_{1/2}-\mathcal B_{-1}$ and $\chi_--\chi_+$ vanish. The variance of the field difference includes the cross term $-2\,{\rm Cov}(\mathcal B_{1/2},\mathcal B_{-1})$. For independent errors $\sigma_k$ within one set, the fractional uncertainty of that estimate is $2\sigma_k/\sqrt{\sum_j k_j^2}$. The ideal $d(3,3)$ sum is $1.458\GeV^2$, giving $1.66\%$ for $\sigma_k=10\MeV$. The field difference in the last row of Sec.~VIII is $1.18\%$ of the input field. These numbers illustrate the precision required. The numerical root brackets do not give statistical confidence intervals.

\textit{Application to collisions.} Neither $u_{\rm fl}$ nor the local field direction is known for each pair. A comparison with data requires integrating the rotated emission tensors over the space-time evolution \cite{SM:Flow} and modeling the correlation between the field and the spectator-plane estimate \cite{SM:Field}. Even at fixed $m$, a field variation $\delta|eB|$ gives $\delta\omega_3\simeq4\delta|eB|/\omega_3$. A $1\%$ change at our reference field shifts the threshold by $4.3\MeV$. This estimate describes sensitivity to a change of field, not a predicted distribution of fields. Detector response must include angular efficiency, migrations in mass and momentum and the finite lepton mass factor in Sec.~IV. These effects can move zeros.

\newpage
\sectionhead{XI. Sign constraints before the three-bin subtraction}
\textit{Positive mass weights.} At fixed $k$ and fixed field, subtracting the first two spin sums in Eq.~(3) of the Letter gives $s_{xx}-s_{yy}=2ue^{-u}[L_{n-1}^{1}(u)]^2(8nb-k^2)/(n\omega^2)$ for all $p_z$. Let $d\nu_k(M)$ be the nonnegative scalar rate measure multiplying $s_{ij}$, including the probability of entering the bin. Then
\[
 C_{xy}=\frac{2ue^{-u}[L_{n-1}^{1}(u)]^2(8nb-k^2)}{n}\frac{\int d\nu_k/\omega^2}
                  {\int (\tr s)\,d\nu_k}.
\]
Zeros of $L_{n-1}^{1}$ do not reverse the sign. For two disjoint ordered momentum bins, a negative first bin requires support above $\sqrt{8nb}$. The higher bin cannot then be positive. This holds with an unpolarized admixture but assumes negligible momentum migration. We integrate over $\omega_3<\sqrt{M_{\rm rec}^2+k^2}<\omega_3+h$. The table gives $C_{xy}$ with $h,\sigma_M,k$ in MeV.
\begin{center}
\begin{tabular}{rr|rr|rr}\toprule
&&\multicolumn{2}{c|}{$d(3,3)$ alone}&\multicolumn{2}{c}{Full spectrum}\\
$h$&$\sigma_M$&$k=200$&$k=400$&$k=200$&$k=400$\\\midrule
0.50&0.25&0.850&0.978&$-0.037$&0.141\\
10&5&0.835&0.955&$-0.096$&0.095\\
20&10&0.821&0.932&$-0.099$&0.094\\
40&20&0.796&0.895&$-0.090$&0.086\\
\bottomrule\end{tabular}
\end{center}
The last row corresponds to Fig.~2 (lower right), sampled every $2\MeV$ from $2$ to $800\MeV$. For $N$ independent pairs at full acceptance the variance in Eq.~(1) is $[20(2+r_z)/7-C_{xy}^2]/N$. At $N=10^4$ this gives standard errors near $0.026$ in the full spectrum at both momenta.

\textit{Ordering in mass.} Fix $0<k<\omega_n$. Since $1/\gamma-1=(M^2-M_*^2)/\omega_n^2$, Eq.~(13) makes $H(M)=N_\lambda/\gamma$ nondecreasing. The ratio $N_\lambda/\tr s$ need not be monotone. For two nonoverlapping reconstructed mass bins in increasing order, write $P_i(M)=\int_{B_i}K(x|M)\,dx$. For $M_2>M_1$ and $x_2>x_1$ the Gaussian response of fixed width satisfies
\[
 \frac{K(x_2|M_2)K(x_1|M_1)}{K(x_2|M_1)K(x_1|M_2)}
 =\exp[(x_2-x_1)(M_2-M_1)/\sigma_M^2]\ge1 .
\]
Integration over $x_i\in B_i$ shows that $P_2/P_1$ is nondecreasing. The sign of the moment in bin $i$ is that of the mean of $H$ with measure $P_i\gamma\,d\nu$, where $d\nu$ is the common rate measure before bin selection. The difference of the means is $\operatorname{Cov}_1(H,P_2/P_1)/\langle P_2/P_1\rangle_1\ge0$ since both functions are nondecreasing. For perfect resolution the two supports are ordered directly. A positive lepton analyzing power can be absorbed into $d\nu$ in this sign argument.

At $(h,\sigma_M)=(0.50,0.25)\MeV$, eight of 170 sites ($k=5,10,\ldots,850\MeV$) give $C_{xz}>0$ followed by $C_{xz}<0$ in bins 0 and 2. The examples below were selected from this scan. The two entries in each column refer to the first and third bins.
\begin{center}
\begin{tabular}{rccc}\toprule
$k$ (MeV) & $C_{xy}$ & $C_{xz}$ & $C_{xz}$ without $d(3,3)$\\\midrule
160 & $(+0.0324,-0.0322)$ & $(+0.0261,-0.0341)$ & $(-0.1113,-0.1062)$\\
395 & $(+0.1347,+0.1047)$ & $(+0.0075,-0.0176)$ & $(-0.0591,-0.0501)$\\
\bottomrule\end{tabular}
\end{center}
At $160\MeV$, even $C_{xy}$ changes sign at fixed $k$. At $395\MeV$ the mass ordering of $C_{xz}$ alone excludes a single equal-level channel. Removing $d(3,3)$ eliminates both $C_{xz}$ reversals. The proof requires common axes and an angle-independent response. It does not apply to the signed subtraction or to an arbitrary mass-dependent resolution.

\newpage
\sectionhead{XII. Equal-level mixtures and the unequal-level contribution}
\textit{A bound on the yield.} With $b_f=|Q_feB|$ and $k^2<8\min_f b_f$, every equal-level annihilation channel with $n\ge1$ gives $s_{xx}-s_{yy}\ge0$. The lowest level has vanishing transverse current. Under common nonnegative weights the result holds for their sum and any unpolarized component. If a fraction $f$ of the trace comes from other sources, positivity of their tensors gives $C_{xy}\ge-f$. For $u,d$ quarks and $150\le k\le250\MeV$, a common $|eB|\ge 3(0.25\GeV)^2/8$ suffices. In the plasma of the Letter the remaining sources are unequal-level annihilation and scattering. A general polarized background could also contribute to $f$.

\textit{Unequal levels.} Denote the sum of $u(1,2)$ and $u(2,1)$ annihilation by $u_{12}$. Put $b=2|eB|/3$, $u=k^2/(2b)$, $E_j^2=m^2+p_z^2+2jb$, $P=E_1E_2$ and $\omega=E_1+E_2$. For one ordering the two transverse oscillator overlaps, up to phases, are
\[
 A_{21}=e^{-u/2}u/\sqrt2,\qquad D_{21}=e^{-u/2}(1-u).
\]
Inserting these into the projectors of Sec.~I gives $s_{xx}=(1-k^2/\omega^2)(K-H)$ and $s_{yy}=K+H$, where $K=(A_{21}^2+D_{21}^2)[1+(p_z^2+m^2)/P]/2$ and $H=\sqrt8\,bA_{21}D_{21}/P$. Interchanging the levels leaves both diagonal entries unchanged. Since $2(P+p_z^2+m^2)=\omega^2-6b$,
\begin{equation}
 s_{xx}-s_{yy}=-\frac{e^{-u}k^2}{4P}
 \left[9-10u+\frac32u^2-\frac b{\omega^2}(u^2-4u+6)\right].
 \label{eq:unequal}
\end{equation}
The interference term $H$ changes sign at $u=1$. At $B_0$, $u=0.329$ and $1.317$ at $k=0.2$ and $0.4\GeV$. Since $0<b/\omega^2\le1/(6+4\sqrt2)$, the bracket is above $5.45$ and below $-1.56$, respectively. These signs hold at every $p_z$ and survive any common positive mass average. The first zero for fixed $p_z$ lies between $354.7$ and $361.0\MeV$.

\textit{Removing channels.} The entries below use the lower right panel of Fig.~2. We subtract the indicated tensor before normalizing by the remaining trace. The last two columns integrate each component with $k\,dk$ at fixed $q_{\parallel B}=0$. Momenta are in MeV.
\begin{center}
\begin{tabular}{lrrrr}\toprule
 & 200 & 400 & $150$--$250$ & $350$--$450$\\\midrule
Full $C_{xy}$ & $-0.0898$ & $+0.0862$ & $-0.0855$ & $+0.0852$\\
$d(3,3)$ yield fraction & 1.35\% & 1.01\% & 1.42\% & 0.99\%\\
$C_{xy}$ without $d(3,3)$ & $-0.1020$ & $+0.0780$ & $-0.0968$ & $+0.0780$\\
$u_{12}$ yield fraction & 45.99\% & 40.31\% & 45.88\% & 40.20\%\\
$C_{xy}$ of $u_{12}$ alone & $-0.2379$ & $+0.1750$ & $-0.2304$ & $+0.1804$\\
$C_{xy}$ without $u_{12}$ & $+0.0362$ & $+0.0263$ & $+0.0372$ & $+0.0212$\\\bottomrule
\end{tabular}
\end{center}
At $200\MeV$, normalized to the full trace, unequal-level annihilation contributes $-0.1353$, equal-level annihilation $+0.0455$ and scattering less than $10^{-6}$ in magnitude. Removing $u_{12}$ eliminates the reversal between the two marked points. The remainder still changes sign between $428$ and $430\MeV$. The full spectrum changes sign at $332$--$334$ and $698$--$700\MeV$. Thus the sign ordering alone does not identify a particular channel. We checked Eq.~\eqref{eq:unequal} against four-component spin traces for both orderings and independently integrated its numerator on the 400-point grid.
\newpage

\sectionhead{XIII. Mass weighting and the magnetic scale}
\textit{Gaussian response.} Let $x=M_{\rm rec}$ have a Gaussian distribution of mean $M$ and variance $\sigma_M^2$ independent of the lepton angles at fixed true kinematics. Take $k$ and the axes as known and neglect the lepton mass. For a compactly supported $C^2$ weight $W(x)$, integration by parts gives $\langle(x-\sigma_M^2\partial_x)W\rangle_M=M\langle W\rangle_M$, with the subscript denoting a conditional expectation. Iterating once gives
\[
 Q_W=(x-\sigma_M^2\partial_x)^2 W
 =(x^2-\sigma_M^2)W-2\sigma_M^2xW'+\sigma_M^4 W'',\qquad
 \langle Q_W\rangle_M=M^2\langle W\rangle_M .
\]
The derivative terms account for migration through the window. A step function would require distributions at its edges. We take $W\ge0$ and assume the angular and mass responses factorize at fixed true kinematics. Below, averages are over all pairs accepted in the indicated reconstructed interval, including the variation of $W$ within it.

\textit{A test without a field estimate.} For a single $(n,n)$ channel at fixed $k$, $s_{xx}$ and $s_{yy}$ in Eq.~(3) of the Letter share the factor $2ue^{-u}[L_{n-1}^{1}(u)]^2/(n\omega^2)$. Using $\omega^2=M^2+k^2$ gives
\begin{equation}
 M^2(s_{xx}-s_{yy})+k^2s_{xx}=8nb\,s_{xx}.
\end{equation}
For $T_i=2-5\hat\ell_i^2$ and $\Delta=T_x-T_y$ the mass response identity then yields
\begin{equation}
 D_W\equiv\langle Q_W\Delta+k^2WT_x\rangle=8nb\langle WT_x\rangle,\qquad
 \mathcal K_W\equiv\frac{D_W}{\langle WT_x\rangle}
 =\frac{4n}{n+1}\overline{k^2}_\lambda .
\end{equation}
The last equality uses the ideal threshold zeros. The single-channel identity also holds in a momentum bin if the individual $k^2$ is retained in each pair weight. It holds where the denominator is positive. The sign test $D_W\ge0$ requires no division. It survives a nonnegative mixture of equal-level channels, including $(0,0)$, and unpolarized sources with common axes and perpendicular emission. Even a distribution of field magnitudes is allowed in an incoherent sum of such tensors. No threshold energy is required to define this test. With finite lepton mass the conditional angular mean of $M^2\Delta+k^2 T_x$ becomes $8nb\,c_\ell r_x+(1-c_\ell)k^2/3\ge0$ by Sec.~IV. The equality for $\mathcal K_W$ assumes $c_\ell=1$.

For any remaining source $M^2(r_x-r_y)+k^2r_x\ge-M^2$. Consequently $-D_W/\langle Q_W\rangle$ bounds its collective fraction from below when each yield is weighted by $M^2W$. This differs from the ordinary yield fraction in Sec.~XII. Positivity holds in expectation. The reconstructed weight $Q_W$ may be negative for individual pairs.

\textit{Broad window.} Use the same endpoints $a,b$ in reconstructed mass as in Fig.~2 (lower right), but take $W=[4z(1-z)]^3$ for $z=(x-a)/(b-a)\in[0,1]$ and zero elsewhere. The following values of $\mathcal K_W$ are in $\GeV^2$.
\begin{center}
\begin{tabular}{rrrrrr}\toprule
$k$ (MeV)& Full & $d(3,3)$ & $u_{12}$ & Without $u_{12}$ & Without $d(3,3)$\\\midrule
200 & $-0.211$ & $0.729$ & $-1.860$ & $+0.106$ & $-0.257$\\
400 & $+0.296$ & $0.729$ & $+0.528$ & $+0.195$ & $+0.284$\\\bottomrule
\end{tabular}
\end{center}
The full spectrum gives $D_W/\langle Q_W\rangle=-0.0752,+0.1854$. We integrated $Q_W$ over the Gaussian response and checked against true-mass weighting. Extending the true-mass range from nine to twelve standard deviations preserves both signs.

\textit{Counting fluctuations.} At fixed true kinematics, angular integration gives $\langle T_x^2\rangle=(17-2r_x)/7$, $\langle T_x\Delta\rangle=(30-11r_x-9r_y)/7$ and $\langle\Delta^2\rangle=20(2+r_z)/7$. Integrating the squared score with the same response gives standard errors of $0.0113$ and $0.0103\GeV^2$ for $D_W=-0.0246$ and $+0.0504\GeV^2$, respectively, for $10^4$ independent accepted pairs per momentum at full acceptance. The ratio of the first mean to its standard error has magnitude $2.2$. This is a fluctuation scale under the full spectrum. Exclusion of a composite null hypothesis requires a separate statistical analysis.

\newpage
\sectionhead{XIII (continued). Interlacing zeros for unequal levels}
Consider annihilation in levels $n,j=n+\ell$ with $n,\ell\ge1$. Put $E_a^2=m^2+p_z^2+2ab$, $\omega=E_n+E_j$, $P=E_nE_j$ and $u=k^2/(2b)$. With the real oscillator translation $\mathcal U=\exp[\sqrt u\,(a^\dagger-a)]$ the two transverse overlaps are
\[
 A_{jn}=\langle j|\mathcal U|n-1\rangle=e^{-u/2}u^{(\ell+1)/2}\sqrt{\tfrac{(n-1)!}{j!}}L_{n-1}^{\ell+1}(u),
 \; D_{jn}=\langle j-1|\mathcal U|n\rangle=e^{-u/2}u^{(\ell-1)/2}\sqrt{\tfrac{n!}{(j-1)!}}L_n^{\ell-1}(u).
\]
With $\sigma_\pm=(\sigma_x\pm i\sigma_y)/2$ the transverse currents are $\tau_x(A_{jn}\sigma_+\pm D_{jn}\sigma_-)$ for $x,y$, up to phases. The relative minus sign reverses the interference term. The traces with $P_{+,j}$ and $P_{-,n}$ of Sec.~I give $s_{xx}=M^2(K-H)/\omega^2$ and $s_{yy}=K+H$, where
\[
 K=\tfrac12(A_{jn}^2+D_{jn}^2)[1+(m^2+p_z^2)/P],\qquad H=2b\sqrt{nj}\,A_{jn}D_{jn}/P .
\]
The other ordering exchanges $A_{jn},D_{jn}$ up to a common phase. In terms of the translation matrix elements $\mathcal U_{rs}=\langle r|\mathcal U|s\rangle$, the field-parallel current gives
\[
 s_{zz}=\tfrac12(\mathcal U_{j,n}^2+\mathcal U_{j-1,n-1}^2)[1+(m^2-p_z^2)/P]+2b\sqrt{nj}\,\mathcal U_{j,n}\mathcal U_{j-1,n-1}/P .
\]
These entries give Fig.~3 of the Letter. In the weighted difference the diagonal part cancels,
\begin{equation}
 \omega^2s_{xx}-M^2s_{yy}=-2M^2H
 =-\frac{4b\sqrt{nj}\,M^2}{P}\,A_{jn}D_{jn} .
\end{equation}
Assume a nonnegative weight and nonzero timelike yield over the complete set of positive roots. All factors outside $A_{jn}D_{jn}$ have fixed sign. Thus $D_W$ changes sign at the positive roots of $P_n=L_n^{\ell-1}$ and $Q_{n-1}=L_{n-1}^{\ell+1}$. The root identities require negligible lepton mass, fixed $b$, one level pair and no additional sources. An unpolarized yield can move these zeros.

\textit{Interlacing and kinematics.} The identities $Q_{n-1}=P_n''-P_n'$ and $uP_n''+(\ell-u)P_n'+nP_n=0$ give $uQ_{n-1}=-\ell P_n'-nP_n$. At successive roots of $P_n$ the signs of $Q_{n-1}$ alternate. The intervening intervals exhaust the $n-1$ roots of $Q_{n-1}$. The zeros of $P_n$ are the eigenvalues of the Jacobi matrix with diagonal $2r+\ell$ for $0\le r<n$ and off-diagonal $\sqrt{r(r+\ell-1)}$ for $1\le r<n$. Factor this matrix as $CC^T$, with $C_{rr}=\sqrt{r+\ell}$ and $C_{r,r-1}=\sqrt r$ and all other entries zero. For a unit vector $v$ put $t=\sum_r r|v_r|^2\le n-1$. The two parts of $C^Tv$ have norms $\sqrt{t+\ell}$ and $\sqrt t$. The triangle inequalities give
\[
 \sqrt{j-1}-\sqrt{n-1}\le\sqrt{t+\ell}-\sqrt t\le\|C^Tv\|
 \le\sqrt{t+\ell}+\sqrt t\le\sqrt{j-1}+\sqrt{n-1}.
\]
By interlacing, every root $u_i$ of either polynomial therefore satisfies
\[
 (\sqrt j-\sqrt n)^2 <(\sqrt{j-1}-\sqrt{n-1})^2
 \le u_i\le(\sqrt{j-1}+\sqrt{n-1})^2<(\sqrt j+\sqrt n)^2 .
\]
The upper bound places all roots inside the timelike domain already at annihilation threshold. The lower bound excludes them from scattering. The zero at $u=0$ from the common factor $u^\ell$ is excluded.

\textit{Inversion.} The roots of $L_a^\alpha$ sum to $a(a+\alpha)$ and their squares sum to $a(a+\alpha)(2a+\alpha-1)$. The odd positions belong to $P_n$ and the even positions to $Q_{n-1}$, giving Eq.~(15) of the Letter. With $S=2nj-n-j$ the complete set also satisfies
\[
 \sum_i u_i=S,\qquad \prod_i u_i=\frac{(j-1)!\,j!}{(\ell-1)!\,(\ell+1)!},\qquad
 \frac{\sum_i k_i^4}{(\sum_i k_i^2)^2}=\frac{n+j-2}{S}.
\]
The last ratio decreases strictly with $j$ for $n\ge2$. For $n=1$ it is unity. For $n=0$ the interference vanishes and $D_W=0$. We checked the polynomial identities for 768 level pairs and both orderings of the spin traces for $1\le n,\ell\le12$.
\newpage
\sectionhead{XIII (continued). A lower bound on unequal-level annihilation}
\textit{The scattering cut.} For $q_j\to q_n\gamma^*$, replace $P_{-,n}$ in the annihilation trace by $P_{+,n}$. The two projectors now have the same energy sign. Both signs are negative in the corresponding antiquark trace. The terms linear in either Hamiltonian vanish, and the bilinear term changes sign relative to annihilation. With $\omega=E_j-E_n$, the same overlaps and $H$ as in Eq.~(S10) give
\[
 K_{\rm sc}=\frac{A_{jn}^2+D_{jn}^2}{2}\left(1-\frac{m^2+p_z^2}{E_nE_j}\right),\qquad
 s_{xx}=\frac{M^2}{\omega^2}(K_{\rm sc}+H),\qquad s_{yy}=K_{\rm sc}-H .
\]
The weighted difference is $2M^2H$ for either charge. Since $E_j-E_n=2b(j-n)/(E_j+E_n)$, timelike emission requires
\[
 0\le u<\frac{(E_j-E_n)^2}{2b}\le(\sqrt j-\sqrt n)^2 .
\]
For $j>n\ge1$ this whole interval lies below the first root of $P_n$. Both polynomials are positive at zero. Hence $A_{jn}D_{jn}>0$ for $k>0$, proving Eq.~(17) of the Letter. For $n=0$ one overlap is absent and the weighted difference vanishes for scattering as well as annihilation. These statements concern the spin-summed, minimally coupled Dirac current with free on-shell energies. We checked the interference term against 972 independent evaluations of the scattering trace.

\textit{Inclusive yield.} Let $\mathcal C$ include annihilation in both orderings of all pairs $j>n\ge1$ and both flavors. Only these channels can contribute negatively. A source with diagonal fractions $r_i$ satisfies $M^2(r_x-r_y)+k^2r_x\ge-M^2$. With a common nonnegative mass weight, averaging over the sources gives
\[
 f_{\mathcal C}^{(M^2W)}
 \equiv\frac{\langle M^2W\,\mathbf{1}_{\mathcal C}\rangle}{\langle M^2W\rangle}
 \ge \max\left(0,-\frac{D_W}{\langle Q_W\rangle}\right).
\]
Here $\langle Q_W\rangle=\langle M^2W\rangle>0$ for the calibrated response. All terms share the same sample normalization. No estimate of $b$ enters the inequality. It also holds for a distribution of field magnitudes with common axes. A general polarized source outside this spectrum would have to be included among the possible negative contributions.

\textit{Channel decomposition.} The table uses the smooth window of Sec.~XIII within the $40\MeV$ bin above $\omega_3$ at $\sigma_M=20\MeV$. For each momentum we give the contribution to $D_W/\langle Q_W\rangle$ and the $M^2W$-weighted fraction, both normalized to the full sample. The entry for $\mathcal C$ includes $u_{12}$.
\begin{center}
\begin{tabular}{lrrrr}\toprule
 &\multicolumn{2}{c}{$k=200\MeV$}&\multicolumn{2}{c}{$k=400\MeV$}\\
Source & Contribution & Fraction & Contribution & Fraction\\\midrule
Equal-level annihilation & $+0.04971$ & $16.37\%$ & $+0.07497$ & $13.48\%$\\
Annihilation with $j>n\ge1$ & $-0.12490$ & $57.07\%$ & $+0.11045$ & $53.12\%$\\
Annihilation with $j>n=0$ & $0$ & $26.57\%$ & $0$ & $33.34\%$\\
All scattering & $<10^{-10}$ & $<0.001\%$ & $<10^{-6}$ & $0.058\%$\\\bottomrule
\end{tabular}
\end{center}
At $200\MeV$ the bound is $7.52\%$. At $400\MeV$ the moment is positive although $\mathcal C$ still accounts for more than half the weighted yield. The sign thus supplies a sufficient condition for the presence of these channels. The unweighted $8.55\%$ bound in Sec.~XII includes scattering and refers to a different momentum interval.

\newpage
\sectionhead{XIII (continued). The $d(2,5)$ threshold in the two-flavor spectrum}
With the parameters of Fig.~2 and ideal mass resolution, $\omega_{25}=\sqrt{m^2+4b_d}+\sqrt{m^2+10b_d}=899.76\MeV$. Using the measure of Eq.~(10) of the Letter at fixed $k$, we form
\[
 B_a=\int_{\omega_{25}+ah}^{\omega_{25}+(a+1)h}
  \left(\omega^2\,dS_{xx}-M^2\,dS_{yy}\right),\qquad U_B=B_0-2B_1+B_2 .
\]
$B_0$ has the sign of $D_W$ for unit weight in the first bin. Subtracting the unnormalized numerators suppresses smooth contributions. The sign bound does not apply to $U_B$.

\begin{figure}[!ht]\centering
\includegraphics[width=.96\linewidth]{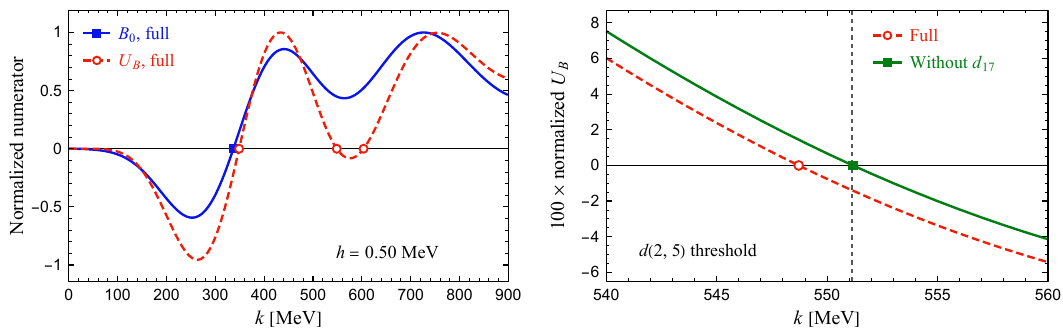}
\caption{Weighted numerators at $h=0.50\MeV$, each scaled by its maximum absolute value over the scan. The right panel resolves the second crossing of $U_B$ with and without $d_{17}$, the sum of $d(1,7)$ and $d(7,1)$ annihilation. The vertical line marks the isolated zero.}
\label{fig:d25}
\end{figure}
We refine sign changes on the grid $k=1,\ldots,899\MeV$. For three crossings let $O=(k_1^2+k_3^2)/2$ and $E=k_2^2$. Then $2b_{\rm eff}=E-O$ and $j_{\rm eff}=E/(E-O)$, without rounding to an integer. For the isolated channel $u=2,5,6$ at all three widths. Momenta and widths are in MeV.
\begin{center}\small
\begin{tabular}{llrrrrr}\toprule
Spectrum & $h$ & $k_1$ & $k_2$ & $k_3$ & $j_{\rm eff}$ & $b_{\rm eff}/b_d$\\\midrule
Isolated $B_0$ & all & 348.57 & 551.14 & 603.74 & 5 & 1\\
Full $B_0$ & 0.25 & 340.08 & --- & --- & --- & ---\\
 & 0.50 & 337.11 & --- & --- & --- & ---\\
 & 1.00 & 333.33 & --- & --- & --- & ---\\\midrule
Full $U_B$ & 0.25 & 348.64 & 550.41 & 603.75 & 5.056 & 0.9864\\
 & 0.50 & 348.82 & 548.71 & 603.66 & 5.187 & 0.9555\\
 & 1.00 & 349.24 & 544.79 & 603.71 & 5.539 & 0.8820\\\midrule
$U_B$ without $d(1,7),d(7,1)$ & 0.25 & 348.57 & 551.14 & 603.75 & 5.000 & 1.0000\\
 & 0.50 & 348.57 & 551.17 & 603.66 & 4.994 & 1.0014\\
 & 1.00 & 348.56 & 551.26 & 603.71 & 4.989 & 1.0027\\\bottomrule
\end{tabular}
\end{center}
The $d(1,7)$ threshold lies $1.105\MeV$ below $\omega_{25}$. Its rapid variation shifts the middle crossing and biases $E-O$. Removing both orderings in the calculation isolates this effect. $B_0$ still has only one resolved crossing at each width. Measured pairs carry no channel labels.

Direct integration of the projected tensor at five momenta checks the result at $h=0.25\MeV$. Raising the scattering cutoff from $4.5$ to $5.4\GeV$ and the quadrature order from 32 to 60 leaves the quoted roots unchanged.
\newpage
\sectionhead{XIII (continued). Predicting the middle crossing}

\textit{A relation among the measured momenta.} Let $O=\mu_{\rm odd}$, $E=\mu_{\rm even}$ and let $V_o$ be the variance of the odd-position values of $k^2$, with divisor $n$. For a complete set of roots of one channel with $j>n\ge2$, the first two power sums of the roots of $L_n^{j-n-1}$ give
\[
 O=2b(j-1),\qquad V_o=(2b)^2(n-1)(j-1),\qquad
 E-O=2b=\frac{V_o}{(n-1)O}.
\]
Thus the odd positions alone give $2b_{\rm odd}=V_o/[(n-1)O]$ and $j_{\rm odd}=1+(n-1)O^2/V_o$. The even positions test this assignment. For $n=2$ one has $E=k_2^2$, $O=(k_1^2+k_3^2)/2$ and $V_o=(k_1^2-k_3^2)^2/4$. Equation (16) of the Letter follows. It uses neither the input field nor an integer fit to $j$.

\textit{Why the isolated roots survive the subtraction in Fig.~S3.} At ideal resolution, fixed energy edges and $0<k<\omega_{25}$, the factor $M^2$ in Eq.~(S10) cancels the rate denominator. For the isolated $d(2,5)$ channel, $B_a=-c_a A_{jn}D_{jn}$ with $c_a>0$ independent of $k$. Write $\mu_i^2=m^2+2ib$, $\omega_\pm=\mu_j\pm\mu_n$ and $\Delta=\mu_j^2-\mu_n^2$. Changing variables from $p_z$ to $\omega$ gives $c_a$ proportional to the integral over that bin of
\[
 L f_jf_n,\qquad L=[(\omega^2-\omega_+^2)(\omega^2-\omega_-^2)]^{-1/2},\qquad
 f_i=f(E_i),\qquad E_{j,n}=(\omega\pm\Delta/\omega)/2 ,
\]
where $f$ is the Fermi distribution at zero chemical potential. The Jacobian follows from $d\omega/dp_z=p_z\omega/(E_n E_j)$ and $2|p_z|\omega=1/L$.

Above threshold $L''>0$ and $-L'/L>2/\omega$. Both energies increase with $\omega$ and their derivatives sum to unity. Since $df/dE=-f(1-f)/T$ and $d^2f/dE^2\ge0$ for positive energy, $-(f_jf_n)'/(f_jf_n)\ge1/(2T)$, where primes denote $\omega$ derivatives. All terms in $(f_jf_n)''$ are nonnegative except possibly the term proportional to $E_j''=\Delta/\omega^3$, giving $(f_jf_n)''/(f_jf_n)\ge-\Delta/(T\omega^3)>-1/(T\omega)$. Thus $(L f_jf_n)''>0$. Integrating its positive second finite difference gives $c_0-2c_1+c_2>0$. The threshold singularity is integrable. Thus $U_B$ has precisely the isolated roots despite the signed subtraction, which cannot be used for the yield bound. This proof is specific to the stated weight and kinematics. With migration or different cuts one must check the coefficient anew.

\textit{Inclusive result.} Put $K=[(k_1^4+k_3^4)/(k_1^2+k_3^2)]^{1/2}$ and $\Delta_2=k_2-K$. Only the last column removes both orderings of $d(1,7)$. Widths and momenta are in MeV.
\begin{center}\small
\begin{tabular}{rrrrrr}\toprule
$h$ & $b_{\rm eff}/b_d$ & $b_{\rm odd}/b_d$ & $K$ & $\Delta_2$ & $\Delta_2$ without $d_{17}$\\\midrule
0.25 & 0.9864 & 0.9995 & 551.14 & $-0.73$ & $-0.005$\\
0.50 & 0.9555 & 0.9976 & 551.04 & $-2.33$ & $+0.109$\\
1.00 & 0.8820 & 0.9950 & 551.06 & $-6.26$ & $+0.160$\\\bottomrule
\end{tabular}
\end{center}
Here $b_{\rm odd}$ happens to be less sensitive to the nearby threshold. Other channels can shift the outer roots as well. Agreement is a necessary condition for the assignment.

For small errors preserving the ordering of all roots, $\operatorname{Var}(\Delta_2)\simeq g^T\Sigma g$ with $\Sigma$ the root covariance, $g_2=1$ and $g_i=k_i(K^2-2k_i^2)/[K(k_1^2+k_3^2)]$ for $i=1,3$. At $h=0.50\MeV$ we find $g=(0.079,1,-0.958)^T$. Independent errors of equal size would give $\sigma_{\Delta_2}=1.39\,\sigma_k$. A common multiplicative momentum calibration rescales $\Delta_2$ and preserves its zero. Missed roots and changes of ordering require a separate analysis. No significance follows from the residual alone.
\newpage
\sectionhead{XIII (continued). Field direction, lepton mass and backgrounds}
\textit{Error in the field direction.} Keep the true $x$ axis and rotate the estimated field direction about $x$ by an angle $\delta$, independently of the decay angles and the mass reconstruction error at fixed true kinematics. Keep the same pairs. Suppose $R_{yz}=0$ at fixed true kinematics and rotation, or that the weighted mixed term averages to zero. For negligible lepton mass we then have
\[
 D_W^{\rm obs}-D_W=\langle M^2W(r_y-r_z)\sin^2\delta\rangle,\qquad
 \epsilon_W=\frac{\langle M^2W\sin^2\delta\rangle}{\langle Q_W\rangle}.
\]
The sign of the shift depends on the source. Since $|r_y-r_z|\le1$, the fraction of annihilation between different excited levels satisfies
\[
 f_{\mathcal C}^{(M^2W)}\ge
 \max\left(0,-D_W^{\rm obs}/\langle Q_W\rangle-\epsilon_W\right).
\]
For a purely field-parallel source and a fixed offset the observed ratio is $-\sin^2\delta$. An offset of $15.9^\circ$ suffices to give $-0.0752$. Conversely, if the observed ratio were $-0.0752$ and an independent calibration gave $\epsilon_W\le\sin^2(10^\circ)$, the lower bound would be $4.50\%$. These examples address only a rotation about the true momentum. A change of the emission geometry, a boost or momentum migration calls for a separate folding of the tensor.

\textit{Lepton mass.} Let $c_\ell=(M^2-4m_\ell^2)/(M^2+2m_\ell^2)$ as in Sec.~IV. At fixed true kinematics, the angular mean of the uncorrected score is
\[
 \langle M^2(T_x-T_y)+k^2T_x\rangle_\Omega
 =c_\ell\,[M^2 C_{xy}+k^2r_x]+(1-c_\ell)k^2/3 .
\]
A channel with nonnegative massless score retains that sign. The uncorrected zeros of an unequal-level channel can move. For known true mass define $\widetilde T_i=(M^2+2m_\ell^2)T_i-2m_\ell^2$. Then $\langle\widetilde T_i\rangle_\Omega=(M^2-4m_\ell^2)r_i$. Replacing $T_i$ by $\widetilde T_i$ in both terms of Eq.~(14) restores the isolated zeros wherever there is support above lepton threshold.

For the Gaussian response let $\mathcal L=x-\sigma_M^2\partial_x$ and take $W\ge0$ of compact support with four continuous derivatives. Repeated integration by parts gives $\langle\mathcal L^a W\rangle_M=M^a\langle W\rangle_M$ for $0\le a\le4$. The reconstructed score is
\[
 [(\mathcal L^4+2m_\ell^2\mathcal L^2)W](T_x-T_y)
 +k^2[(\mathcal L^2+2m_\ell^2)W]T_x-2m_\ell^2k^2W .
\]
Its conditional mean is $(M^2-4m_\ell^2)\langle W\rangle_M[M^2 C_{xy}+k^2 r_x]$. This is a distinct weight. The numerical example uses the massless score and the $C^2$ window of Sec.~XIII.

\textit{Isotropic background.} In Fig.~3 take $p_z=m=0$, $2b=1$, and add $\rho I/3$ to the spin tensor, keeping the common exponential in the overlaps. The numerator becomes
\[
 -2(\omega^2-u)A_{52}D_{52}+\rho u/3,\qquad \omega=\sqrt2+\sqrt5 .
\]
Near $u=0$ the first term is negative and of order $u^3$. An arbitrarily small constant $\rho>0$ dominates sufficiently close to the origin. For $\rho=0.01\,\tr s(1)$ the four roots on $0<u\le8$ are $0.0095,1.9990,5.0173,5.9725$. Missing the first would overestimate $b$ by $3.15\%$. The $1\%$ refers only to the background-to-signal ratio at $u=1$. Isotropic dilution reduces the magnitude of $L_\lambda$ but preserves its zeros.
\newpage
\sectionhead{XIII (continued). Variations in field strength and orientation}

\textit{Fixed window, distributed field strength.} The sign implication needs no input value of $|eB|$. The abundance of each channel in a chosen window, however, depends on the field. At $k=200\MeV$ we keep the reconstructed energy interval $[\omega_3(B_0),\omega_3(B_0)+40\MeV]$ and the smooth weight of Sec.~XIII fixed, with $\sigma_M=20\MeV$. Let source volumes be distributed uniformly in $|eB|/|eB_0|\in[1-a,1+a]$ at fixed temperature and field direction. We integrate the unnormalized numerator and the $M^2W$-weighted yield separately before forming the ratio $d_W=D_W/\langle Q_W\rangle$.
\begin{center}
\begin{tabular}{rrrr}\toprule
$a$ & $d_W$ & Lower bound & $f_{\mathcal C}^{(M^2W)}$ from the rates\\\midrule
0 & $-0.0752$ & $7.52\%$ & $57.07\%$\\
0.10 & $-0.0653$ & $6.53\%$ & $55.04\%$\\
0.20 & $-0.0346$ & $3.46\%$ & $49.95\%$\\
0.30 & $+0.0037$ & $0$ & $45.00\%$\\\bottomrule
\end{tabular}
\end{center}
At $a=0.30$ the ordinary $C_{xy}$ remains negative ($-0.0138$), whereas $d_W$ is positive. The signs refer to different angular weights. This example does not give a universal critical width. We varied the field and longitudinal integration orders from $(16,48)$ to $(32,72)$ and the scattering cutoff from $2.8$ to $4.5\GeV$.

\textit{A common unknown rotation.} Suppose the momentum axis $x$ and perpendicular geometry are known. Choose a single momentum direction or align the transverse bases so that the true $y$ direction has the same components $v$ for every pair. With full or corrected angular acceptance define, for $a,b\in\{y,z\}$ in that reference basis,
\[
 H_{ab}=\frac{\langle Q_W(2\delta_{ab}-5\hat\ell_a\hat\ell_b)\rangle}{\langle Q_W\rangle},\qquad
 A=\frac{\langle (Q_W+k^2W)T_x\rangle}{\langle Q_W\rangle}.
\]
The ratio in the true basis is $A-v^THv$. Since $v^THv\ge\lambda_{\min}(H)$ for every unit vector, the fraction obeys
\[
 f_{\mathcal C}^{(M^2W)}\ge\max\{0,\lambda_{\min}(H)-A\}.
\]
At $B_0$ the true basis gives $H_{yy}=0.34499$, $H_{zz}=0.39945$, $H_{yz}=0$ by reflection symmetry and $A=0.26980$. The lower bound remains $7.52\%$ for any common rotation. A pure field-parallel source gives zero. If two such sources with orthogonal field axes have equal weights, $H=I_2/2$ and $A=0$. Applying the common-axis formula would then give a spurious $50\%$ bound. In data the off-diagonal moment must also be measured. A joint confidence region for $A,H$ can be used to bound the fraction conservatively, including near degenerate eigenvalues.

\textit{Angular efficiency.} Consider an isotropic source at $M=0.85\GeV$, $k=0.20\GeV$ with uncorrected efficiency proportional to $1+c(\hat\ell_x^2-\hat\ell_y^2)$. Its distribution would give apparent fractions $(1-2c,1+2c,1)/3$. Writing $\kappa=k^2/M^2$, the apparent ratio for the specified axes is
\[
 d_{\rm obs}=[\kappa-(4+2\kappa)c]/3 .
\]
At $c\simeq0.06834$ this mimics $-0.0752$ for the specified axes. For $0<c<1/2$ the smaller transverse eigenvalue is $1/3$. The rotation-invariant analysis would still give a spurious lower bound of $[2c(1+\kappa)-\kappa]/3\simeq2.96\%$. This example assumes an angular modulation solely to illustrate the need for efficiency corrections.
\newpage
\sectionhead{XIII (continued). An ordinary yield bound from a mass sideband}

\textit{A sharp reconstructed mass cut.} For a sharp window the derivatives entering $Q_W$ are distributions. A low-mass sideband instead allows us to bound the ordinary fraction $f_{\mathcal C}(B)$ of annihilations between different excited levels in a reconstructed mass interval $B=[a,b]$. Use the common axes of the Letter, negligible lepton mass, negligible momentum migration and full or corrected angular acceptance. Choose a true mass scale $0<M_0<a$ in advance.

By Eqs.~(14) and (17) of the Letter, every source outside $\mathcal C$ satisfies $M^2 C_{xy}+k^2 r_x\ge0$ at fixed true kinematics. Thus for $M\ge M_0$,
\[
 C_{xy}+\frac{k^2}{M_0^2}r_x
 \ge C_{xy}+\frac{k^2}{M^2}r_x\ge0.
\]
For any source at any mass the left side is at least $-1$. Let $\epsilon$ bound the proportion of pairs in $B$ with true mass below $M_0$. The union of these pairs and those from $\mathcal C$ has fraction at most $\epsilon+f_{\mathcal C}(B)$. Averaging over $B$ gives
\[
 f_{\mathcal C}(B)\ge
 \max\left\{0,-C_{xy}(B)-\frac{\langle k^2T_x\rangle_B}{M_0^2}-\epsilon\right\}.
\]
Here $C_{xy}(B)$ is the ordinary angular moment in Fig.~2 (lower right), and $T_x=2-5\hat\ell_x^2$. At finite momentum bin width each pair retains its own $k^2$.

\textit{Sideband control.} At fixed $k$, choose a lower sideband $S=[M_0,a)$ with the same exposure. Let $P_J(M,k)$ be the probability of entering interval $J$ at true mass $M$. By the Gaussian likelihood ratio in Sec.~XI, $P_B/P_S$ increases with $M$. For $M<M_0$,
\[
 P_B(M,k)\le R(k)P_S(M,k),\qquad R(k)=\frac{P_B(M_0,k)}{P_S(M_0,k)} .
\]
Integration against any nonnegative true spectrum gives $\epsilon=R N_S/N_B$ as a valid upper bound at fixed $k$, where $N_J$ denotes the expected yield. In a momentum interval use
\[
 \epsilon=\frac{1}{N_B}\int R(k)\,dN_S(k).
\]
Both endpoints of $B$ may depend on $k$. A different detector response requires a calibrated upper bound on $P_B/P_S$ below $M_0$ for all contributing kinematics. The response must factorize in mass and angle after corrections. The probability ratio bound must cover all unresolved detector conditions.

\textit{Two-flavor example.} Set $M_0=750\MeV$, $\sigma_M=20\MeV$ and use the $40\MeV$ energy bin of Fig.~2. At $k=200\MeV$, $B=[830.12,871.21]\MeV$ and $R=6.18\times10^{-5}$. The second row is integrated with $k\,dk$ at $q_{\parallel B}=0$. The same true mass domain is used for both yields at each $k$.
\begin{center}\small
\begin{tabular}{lrrrrrr}\toprule
$k$ (MeV) & $-C_{xy}(B)$ & $\langle k^2T_x\rangle_B/M_0^2$ & $N_S/N_B$ & $\epsilon$ & Bound & $f_{\mathcal C}(B)$\\\midrule
200 & 0.08984 & 0.01811 & 2.174 & 0.00013 & $7.16\%$ & $57.13\%$\\
150--250 & 0.08552 & 0.01892 & 2.135 & 0.00036 & $6.62\%$ & $57.01\%$\\\bottomrule
\end{tabular}
\end{center}
At $k=200\MeV$ the lower bound stays positive provided the calibrated upper bound on $P_B/P_S$ is below $0.0329$, for the yields in the table. The $8.55\%$ bound in Sec.~XII includes scattering and annihilation involving the lowest level. The $6.62\%$ bound applies to $\mathcal C$ alone in the same ordinary sample. The $7.52\%$ result uses an $M^2W$-weighted sample at fixed $k$. These are population bounds. A confidence limit would require a joint analysis of the angular moments, bin counts, relative efficiencies and response uncertainties.
\newpage
\sectionhead{XIII (continued). Recovering the equal-level threshold zeros}
\textit{One smooth window.} For a specified threshold energy put $M_*^2=\omega_n^2-k^2$. Use the weight
\[
 V_\lambda=M_*^2 WT_x-Q_W[T_z+\lambda(T_x-T_y)] .
\]
Combining the conditional mean with Sec.~II gives the unnormalized expectation
\[
 \int d\nu\,(\tr s)\langle V_\lambda\rangle_{M,\Omega}
 =N_\lambda^*\int d\nu\, M^2\gamma\langle W\rangle_M .
\]
The integral multiplying $N_\lambda^*$ is positive for a nonnegative window with nonzero timelike yield. This recovers the threshold zeros for a single channel in expectation. It requires the candidate energy $\omega_n$. A term $\rho I$ in $s$ adds $\rho(M_*^2-M^2)\langle W\rangle_M$ to the integrand, so this projection no longer cancels isotropic backgrounds. Nor does it undo a physical width in the quark propagators.

For $h=0.50\MeV$, $\sigma_M=0.25\MeV$, let $M_i=[(\omega_3+ih)^2-k^2]^{1/2}$ and take $W=[4z(1-z)]^3$ for $z=(x-M_0)/(M_3-M_0)\in[0,1]$, zero otherwise. We integrate over $p_z$ and reconstructed mass and scan $1\le k\le853\MeV$ in $1\MeV$ steps. Each row below has six crossings per moment. The first three rows use the signed weight from Eq.~(11). The last two use the smooth window. The maximum absolute displacement refers to all 18 roots relative to threshold.
\begin{center}
\begin{tabular}{lrrr}\toprule
Isolated $d(3,3)$ & $\max|\delta k|$ (MeV)&$\chi_-$&$\chi_+$\\\midrule
Eq.~(11), no projection &0.162&1.000217&1.000208\\
Projection with true $M^2$ &0&0.999863&0.999863\\
Substitution of $x^2$ for $M^2$ &0.035&0.999484&0.999491\\
Smooth window with $x^2W$ &0.009&0.999926&0.999927\\
Smooth window with $Q_W$ &0&0.999863&0.999863\\\bottomrule
\end{tabular}
\end{center}
The two zeros in the displacement column follow analytically. For the signed case the common integral was checked to be positive on the grid. We raised the Gauss--Legendre orders from $(32,64)$ to $(56,96)$ for longitudinal momentum panels and the Gaussian integral, respectively.

\textit{Two windows using only polarization differences.} Let $A_i=\langle W_i(T_x-T_z)\rangle$, $D_i=\langle W_i(T_x-T_y)\rangle$, and $J_i=\langle(Q_{W_i}-M_*^2W_i)(T_x-T_y)\rangle$. Equation~(13) gives
\[
 \frac{A_i}{D_i}=\frac{N_0^*}{s_{xx}^*-s_{yy}^*}+\frac{J_i/D_i}{8nb-k^2},\qquad
 \frac{A_1J_2-A_2J_1}{D_1J_2-D_2J_1}=\lambda\quad\text{at a zero of }L_\lambda .
\]
These ratios cancel an isotropic contribution. They require nonzero $D_i$ and distinct $J_i/D_i$. We check the second equality at all 18 isolated roots using the windows $[M_0,M_3]$ and $[M_3,M_6]$ with the same rescaled shape. At $k=400\MeV$, $A_i/D_i$ rises from $0.9815$ to $0.9862$ in the isolated channel but falls from $0.0278$ to $-0.0484$ in the full spectrum. Small differences make the inferred slope sensitive to statistical fluctuations.

\newpage
\sectionhead{XIV. Statistical correlations in the six-crossing example}
\textit{Origin of the shift.} At $(h,\sigma_M)=(0.50,0.25)\MeV$ in Fig.~2 (lower left) of the Letter let $k_{\lambda j}$ be the $j$th ordered crossing in the full spectrum, and $k_{\lambda j}^*$ the corresponding threshold root. With momenta in GeV define
\[
 d_j=\frac{(k_{1/2,j}^2-k_{1/2,j}^{*2})-(k_{-1,j}^2-k_{-1,j}^{*2})}{16}.
\]
Since the ideal means coincide, $\sum_j d_j=\mathcal B_{1/2}-\mathcal B_{-1}$. The last helicity and field-axis roots move from $831.9$ to $827.0\MeV$ and from $802.6$ to $808.2\MeV$, respectively. Thus $d_6=1.068\times10^{-3}\GeV^2$ out of a net $1.077\times10^{-3}\GeV^2$. The first five terms partially cancel. This fraction measures the net signed displacement, not the fraction of the statistical variance.

\textit{Joint distribution.} For $\bm a=(1-\lambda,\lambda,-1)$ and $\bm b=(1-\lambda',\lambda',-1)$ the single-pair scores are $V_a=-5w_j\sum_i a_i\hat\ell_i^2$ and $V_b$ defined analogously. Averaging their product with the angular distribution of the Letter and the probabilities $Y_j/Y_{\rm tot}$ gives
\[
 C_{ab}\equiv\operatorname{Cov}(V_a,V_b)=
 \frac{10}{7Y_{\rm tot}}\sum_{j,i} w_j^2 a_i b_i (3Y_j-2S_{j,ii})-f_\lambda f_{\lambda'} .
\]
The result for $\lambda=\lambda'=0$ reproduces Sec.~V. We check the tensor contraction by direct angular quadrature at 170 momenta. With the local slopes treated as known, the final $f_{-1}$ and $f_{1/2}$ crossings require approximately $8.3\times10^6$ and $1.5\times10^7$ pairs per momentum, respectively, for a $10\MeV$ standard error.

At each $k=\Delta k,2\Delta k,\ldots,850\MeV$ we draw the two moments jointly from a Gaussian with the thermal means and covariance $C/N$. We use $N$ independent pairs per momentum across the three bins, full acceptance and independent samples at different momenta. We count all sign changes without smoothing or prior root locations and interpolate linearly. Each row summarizes 50\,000 scans. The last two columns give the mean and standard deviation of $G_B=100(\mathcal B_{1/2}-\mathcal B_{-1})/|eB_0|$ conditional on six crossings on each axis.
\begin{center}
\begin{tabular}{rrrrr}\toprule
$\Delta k$ (MeV)& $N$ & Both counts equal six & Mean $G_B$ & SD of $G_B$\\\midrule
10&$10^7$&4.69\%&1.28&1.61\\
10&$10^8$&95.66\%&1.17&0.65\\
10&$10^9$&100\%&1.18&0.22\\
5&$5\times10^7$&11.47\%&1.21&0.76\\\bottomrule
\end{tabular}
\end{center}
Without fluctuations the $10\MeV$ grid gives $G_B=1.180$, compared with $1.182$ from the refined roots. The second and fourth rows have the same total count. The finer grid permits more noise-induced sign changes. Propagating the four joint sign probabilities and the two crossing counts from site to site gives $95.79\%$ and $11.43\%$ for these rows. These probabilities characterize the counting algorithm. They neither guarantee correct identification of every root nor specify an attainable collision yield.

{\small
\makeatletter
\let\thebibliography\NAT@thebibliography
\let\endthebibliography\endNAT@thebibliography
\makeatother
}
\end{document}